\PassOptionsToPackage{unicode}{hyperref}
\PassOptionsToPackage{hyphens}{url}
\PassOptionsToPackage{dvipsnames,svgnames,x11names}{xcolor}
\documentclass[
  12pt]{article}

\usepackage{amsmath,amssymb}
\usepackage{iftex}
\ifPDFTeX
  \usepackage[T1]{fontenc}
  \usepackage[utf8]{inputenc}
  \usepackage{textcomp} 
\else 
  \usepackage{unicode-math}
  \defaultfontfeatures{Scale=MatchLowercase}
  \defaultfontfeatures[\rmfamily]{Ligatures=TeX,Scale=1}
\fi
\usepackage{lmodern}
\ifPDFTeX\else  
\fi
\IfFileExists{upquote.sty}{\usepackage{upquote}}{}
\IfFileExists{microtype.sty}{
  \usepackage[]{microtype}
  \UseMicrotypeSet[protrusion]{basicmath} 
}{}
\makeatletter
\@ifundefined{KOMAClassName}{
  \IfFileExists{parskip.sty}{%
    \usepackage{parskip}
  }{
    \setlength{\parindent}{0pt}
    \setlength{\parskip}{6pt plus 2pt minus 1pt}}
}{
  \KOMAoptions{parskip=half}}
\makeatother
\usepackage{xcolor}
\usepackage[top=1in,bottom=1in,left=1.25in,right=1in]{geometry}
\makeatletter
\ifx\paragraph\undefined\else
  \let\oldparagraph\paragraph
  \renewcommand{\paragraph}{
    \@ifstar
      \xxxParagraphStar
      \xxxParagraphNoStar
  }
  \newcommand{\xxxParagraphStar}[1]{\oldparagraph*{#1}\mbox{}}
  \newcommand{\xxxParagraphNoStar}[1]{\oldparagraph{#1}\mbox{}}
\fi
\ifx\subparagraph\undefined\else
  \let\oldsubparagraph\subparagraph
  \renewcommand{\subparagraph}{
    \@ifstar
      \xxxSubParagraphStar
      \xxxSubParagraphNoStar
  }
  \newcommand{\xxxSubParagraphStar}[1]{\oldsubparagraph*{#1}\mbox{}}
  \newcommand{\xxxSubParagraphNoStar}[1]{\oldsubparagraph{#1}\mbox{}}
\fi
\makeatother

\providecommand{\tightlist}{%
  \setlength{\itemsep}{0pt}\setlength{\parskip}{0pt}}\usepackage{longtable,booktabs,array}
\usepackage{calc} 
\usepackage{etoolbox}
\makeatletter
\patchcmd\longtable{\par}{\if@noskipsec\mbox{}\fi\par}{}{}
\makeatother
\IfFileExists{footnotehyper.sty}{\usepackage{footnotehyper}}{\usepackage{footnote}}
\makesavenoteenv{longtable}
\usepackage{graphicx}
\makeatletter
\newsavebox\pandoc@box
\newcommand*\pandocbounded[1]{
  \sbox\pandoc@box{#1}%
  \Gscale@div\@tempa{\textheight}{\dimexpr\ht\pandoc@box+\dp\pandoc@box\relax}%
  \Gscale@div\@tempb{\linewidth}{\wd\pandoc@box}%
  \ifdim\@tempb\p@<\@tempa\p@\let\@tempa\@tempb\fi
  \ifdim\@tempa\p@<\p@\scalebox{\@tempa}{\usebox\pandoc@box}%
  \else\usebox{\pandoc@box}%
  \fi%
}
\def\fps@figure{htbp}
\makeatother
\NewDocumentCommand\citeproctext{}{}
\NewDocumentCommand\citeproc{mm}{%
  \begingroup\def\citeproctext{#2}\cite{#1}\endgroup}
\makeatletter
 \let\@cite@ofmt\@firstofone
 \def\@biblabel#1{}
 \def\@cite#1#2{{#1\if@tempswa , #2\fi}}
\makeatother
\newlength{\cslhangindent}
\newlength{\csllabelwidth}
\newenvironment{CSLReferences}[2] 
 {\begin{list}{}{%
  \setlength{\itemindent}{0pt}
  \setlength{\leftmargin}{0pt}
  \setlength{\parsep}{0pt}
  \ifodd #1
   \setlength{\leftmargin}{\cslhangindent}
   \setlength{\itemindent}{-1\cslhangindent}
  \fi
  \setlength{\itemsep}{#2\baselineskip}}}
 {\end{list}}
\usepackage{calc}

\newcommand{\CSLLeftMargin}[1]{\parbox[t]{\csllabelwidth}{\strut#1\strut}}
\newcommand{\CSLRightInline}[1]{\parbox[t]{\linewidth - \csllabelwidth}{\strut#1\strut}}

\usepackage{lmodern}
\usepackage{float}
\usepackage{caption}
\usepackage{setspace}
\usepackage{etoolbox}
\AtBeginEnvironment{abstract}{\singlespacing}

\AtBeginDocument{%
  \author{%
    \parbox{0.96\textwidth}{%
      \centering
      \setstretch{1.1}%
      {\large
        Haoyun Li\textsuperscript{1}\quad
        Abhinav Prakash Gahlot\textsuperscript{2}\\[0.35em]
        Ziyi Yin\textsuperscript{1}\quad
        Felix J. Herrmann\textsuperscript{1,2,3}\\[0.9em]}%
      {\small
        \textsuperscript{1}School of Computational Science and Engineering\\[0.25em]
        \textsuperscript{2}School of Earth and Atmospheric Sciences\\[0.25em]
        \textsuperscript{3}School of Electrical and Computer Engineering\\[0.45em]
        Georgia Institute of Technology, Atlanta, GA, USA}%
    }%
  }%
}
\makeatletter
\@ifpackageloaded{caption}{}{\usepackage{caption}}
\AtBeginDocument{%
\ifdefined\contentsname
  \renewcommand*\contentsname{Table of contents}
\else
  \newcommand\contentsname{Table of contents}
\fi
\ifdefined\listfigurename
  \renewcommand*\listfigurename{List of Figures}
\else
  \newcommand\listfigurename{List of Figures}
\fi
\ifdefined\listtablename
  \renewcommand*\listtablename{List of Tables}
\else
  \newcommand\listtablename{List of Tables}
\fi
\ifdefined\figurename
  \renewcommand*\figurename{Figure}
\else
  \newcommand\figurename{Figure}
\fi
\ifdefined\tablename
  \renewcommand*\tablename{Table}
\else
  \newcommand\tablename{Table}
\fi
}
\@ifpackageloaded{float}{}{\usepackage{float}}
\floatstyle{ruled}
\@ifundefined{c@chapter}{\newfloat{codelisting}{h}{lop}}{\newfloat{codelisting}{h}{lop}[chapter]}
\floatname{codelisting}{Listing}

\makeatother
\makeatletter
\@ifpackageloaded{caption}{}{\usepackage{caption}}
\@ifpackageloaded{subcaption}{}{\usepackage{subcaption}}
\makeatother

\usepackage{bookmark}

\IfFileExists{xurl.sty}{\usepackage{xurl}}{} 
\hypersetup{
  pdftitle={Uncertainty-Informed Optimal Control of Subsurface Storage via Digital Twins},
  pdfauthor={Haoyun Li; Abhinav Prakash Gahlot; Ziyi Yin; Felix J. Herrmann},
  pdfkeywords={geological carbon storage, uncertainty
quantification, digital twins, pressure-constrained optimization, data
assimilation, reservoir simulation},
  colorlinks=true,
  linkcolor={blue},
  filecolor={Maroon},
  citecolor={blue},
  urlcolor={blue},
  pdfcreator={LaTeX via pandoc}}

\title{Uncertainty-Informed Optimal Control of Subsurface Storage via
Digital Twins}
\author{Haoyun Li \and Abhinav Prakash Gahlot \and Ziyi Yin \and Felix
J. Herrmann}
\date{}

\begin{document}
\maketitle
\begin{abstract}
Geological carbon storage requires injection-rate control under
uncertainty in permeability, reservoir pressure, and CO\textsubscript{2}
saturation. We develop a digital twin that uses sequential monitoring
updates to maximize cumulative injected CO\textsubscript{2} mass subject
to reservoir-pressure limits. A conditional normalizing flow generates
posterior pressure and saturation samples conditioned on imaging-based
summary statistics from prestack time-lapse seismic data and on well-log
measurements. Each posterior state sample is paired with a permeability
realization. For each pair, we optimize the schedule's final rate to
maximize cumulative injected mass. A multiphase-flow simulator predicts
reservoir pressure for each schedule evaluated by the optimizer. Each
optimization imposes either a Probability of Failure (PoF) constraint,
which bounds the fraction of reservoir-cell and output-time combinations
exceeding the pressure limit, or a Conditional Value-at-Risk (CVaR)
constraint, which bounds the mean of the largest normalized exceedance
losses. An empirical cumulative distribution function and nonparametric
bootstrap select one injection-rate endpoint from the ensemble of
optimized endpoints. Model predictive control repeats this calculation
after each posterior update, using a horizon of two monitoring
intervals. Numerical experiments use a two-dimensional reservoir model
based on the North Sea Compass benchmark, 128 ensemble members, and
approximately \(1.3 \times 10^5\) grid cells. CVaR separates the
selected loss-tail fraction from its permitted mean severity. Across the
three control cases compared over four monitoring steps, allowing
nonzero mean loss under CVaR yields greater cumulative injected mass and
more pressure exceedance than the PoF settings.
\end{abstract}

\noindent\begin{minipage}{\linewidth}


\end{minipage}

\textbf{Corresponding author:} Felix J. Herrmann
(\href{mailto:felix.herrmann@gatech.edu}{\nolinkurl{felix.herrmann@gatech.edu}})

\textbf{ORCID:} Haoyun Li
(\href{https://orcid.org/0009-0000-5139-3949}{0009-0000-5139-3949});
Abhinav Prakash Gahlot
(\href{https://orcid.org/0009-0008-7580-1220}{0009-0008-7580-1220});
Ziyi Yin
(\href{https://orcid.org/0000-0002-5024-8771}{0000-0002-5024-8771});
Felix J. Herrmann
(\href{https://orcid.org/0000-0003-1180-2167}{0000-0003-1180-2167})


\section{Introduction}\label{introduction}

Subsurface injection and storage operations require injection schedules
that meet operational objectives while limiting reservoir pressure. In
CO\(_2\) enhanced oil recovery, injection rate influences oil recovery
{[}\citeproc{ref-AWAN2025129}{1}{]}, and CO\(_2\) injection can be
combined with geological storage {[}\citeproc{ref-GODEC20112162}{2}{]}.
Underground hydrogen storage requires pressure management during
injection and withdrawal {[}\citeproc{ref-miocic2023hydrogen}{3}{]}.
Geological carbon storage (GCS) involves injecting CO\(_2\) into
reservoir formations for long-term storage
{[}\citeproc{ref-benson2008CO2}{4}--\citeproc{ref-HOSA20111855}{7}{]}.
Reservoir pressure above geomechanical limits can induce fracturing or
fault reactivation and may compromise containment
{[}\citeproc{ref-BIRKHOLZER2015203}{8}--\citeproc{ref-white2014geomechanical}{11}{]}.
Selecting an injection schedule therefore requires pressure predictions
under uncertain reservoir conditions.

Monitoring provides information about these reservoir conditions. At
Sleipner, time-lapse seismic surveys have imaged the evolution of the
injected CO\(_2\) plume {[}\citeproc{ref-chadwick20054DSQ}{12}{]}. The
uncertainty-aware digital shadow of
{[}\citeproc{ref-10.1093ux2fgjiux2fggaf176}{13}{]} uses monitoring data
to update the posterior distribution of reservoir pressure and CO\(_2\)
saturation, which describes their uncertainty given the available
observations. Its conditional normalizing flow (CNF) is trained on
simulated state-observation pairs and generates samples from an
approximate posterior distribution conditioned on time-lapse seismic
summaries and well-log measurements
{[}\citeproc{ref-10.1093ux2fgjiux2fggaf176}{13},
\citeproc{ref-gahlot2024digitaltwingeologicalcarbon}{14}{]}. Different
permeability realizations lead to different flow predictions, and
incomplete, noisy observations leave uncertainty in the inferred
pressure and saturation (Section~\ref{sec-from-uncertainty}).

We extend this digital shadow into a digital twin by using its posterior
state samples for injection-schedule optimization and statistical rate
selection. The selected schedule changes the reservoir conditions, and
subsequent monitoring data update the state estimates before the next
control decision. We evaluate this monitoring-control framework in
numerical experiments for GCS, with the objective of maximizing
cumulative injected CO\(_2\) mass subject to a pressure-exceedance
constraint.

Injection during one monitoring interval affects reservoir pressure in
subsequent intervals. We use model predictive control (MPC) with
nonlinear flow simulations to predict pressure over a horizon extending
beyond the current monitoring interval
{[}\citeproc{ref-Rawlings2017MPC}{15},
\citeproc{ref-Mayne2014MPC}{16}{]}. Only the injection schedule selected
for the current interval is applied. After new monitoring data update
the state posterior, the control problem is solved again using the
updated state samples.

Injection control must account for uncertain permeability
{[}\citeproc{ref-deutsch1998geostatistical}{17}--\citeproc{ref-yin2024timelapse}{19}{]}
and for posterior uncertainty in reservoir pressure and CO\(_2\)
saturation {[}\citeproc{ref-10.1093ux2fgjiux2fggaf176}{13},
\citeproc{ref-oliver2008inverse}{20}--\citeproc{ref-evensen2009data}{22}{]}.
Different state-permeability pairs lead to different predicted pressure
fields for the same injection schedule. We evaluate pressure exceedance
across reservoir cells and simulator output times because pressure
evolves in time and both the pressure field and the specified pressure
limit vary spatially.

We constrain pressure exceedance using either Probability of Failure
(PoF) or Conditional Value-at-Risk (CVaR). PoF limits the fraction of
grid-cell and output-time combinations at which simulated pressure
exceeds the limit. CVaR limits the average magnitude of the largest
normalized pressure-limit violations
{[}\citeproc{ref-RockafellarUryasev2000}{23},
\citeproc{ref-sarykalin2008value}{24}{]}. Each optimization enforces one
of these constraints, not both.

The control ensemble pairs pressure-saturation state samples with
permeability realizations, using initialized states at the first step
and posterior samples thereafter. For each pair, we optimize an
injection schedule and record the final scheduled rate within the
current monitoring interval. We form an empirical cumulative
distribution function (ECDF) from these rate endpoints and use a
nonparametric bootstrap to quantify uncertainty from the finite ensemble
{[}\citeproc{ref-efron1979bootstrap}{25},
\citeproc{ref-vaart1998asymptotic}{26}{]}. We select an endpoint from
the lower tail to reduce the estimated probability of violating the
selected PoF or CVaR constraint across state-permeability pairs
(Section~\ref{sec-rate-selection}).

MPC repeats injection-schedule optimization and statistical rate
selection after each posterior update, connecting state estimation to
operational decisions within the digital-twin loop
{[}\citeproc{ref-Kapteyn2021Digital}{27}{]}.

The remainder of the paper develops this workflow.
Section~\ref{sec-background} introduces the reservoir model and
monitoring-based state estimation, and Section~\ref{sec-challenges}
describes the uncertainty and pressure constraints.
Section~\ref{sec-physics-opt} and Section~\ref{sec-rate-selection}
present injection-schedule optimization and statistical rate selection,
respectively. Section~\ref{sec-mpc} specifies the initialization and
repeated monitoring-control updates. Section~\ref{sec-results} compares
injected CO\(_2\) mass and pressure exceedance under PoF and CVaR
control, and Section~\ref{sec-conclusion} summarizes the findings and
limitations.

\section{Digital-Twin Workflow and Monitoring
Inputs}\label{sec-background}

The digital shadow supplies posterior pressure-saturation samples for
injection control after each monitoring update
{[}\citeproc{ref-10.1093ux2fgjiux2fggaf176}{13}{]}. These samples
initialize the flow simulations used to optimize injection schedules. We
define the reservoir state, permeability ensemble, and monitoring inputs
before summarizing the monitoring-control loop.

The numerical experiments use a reservoir model derived from the North
Sea Compass model {[}\citeproc{ref-Jones2012}{28}{]}. The modeled
cross-section is divided into \(512\times256\) rectangular grid cells,
each \(6.25\) m wide and \(6.25\) m high;
Section~\ref{sec-appendix-physics} gives the full reservoir setup. At
monitoring step \(k=1,\ldots,4\), corresponding to time
\(t_k=kT_{\mathrm{step}}\) with \(T_{\mathrm{step}}=480\) days, the
reservoir state is \(\mathbf{x}_k=(\mathbf{p}_k,\mathbf{S}_k)\). The
arrays \(\mathbf{p}_k\) and \(\mathbf{S}_k\) contain one
reservoir-pressure value and one CO\(_2\)-saturation value per grid cell
at time \(t_k\). Together, the cell pressures form the \emph{pressure
field}, the spatial distribution of reservoir pressure. Let
\(\boldsymbol{\kappa}\) denote the array of absolute-permeability values
assigned to these cells.

Geological uncertainty is represented here by an ensemble of \(M=128\)
permeability realizations \(\{\boldsymbol{\kappa}^{(m)}\}_{m=1}^M\)
drawn from \(p(\boldsymbol{\kappa})\), following the digital-shadow
setup {[}\citeproc{ref-10.1093ux2fgjiux2fggaf176}{13}{]}. In each
realization, vertical permeability \(\kappa_v\) is set to 36\% of
horizontal permeability \(\kappa_h\), so \(\kappa_v=0.36\kappa_h\).
Permeability is fixed during each forward simulation. At monitoring step
\(k\), \(\boldsymbol{\kappa}_k^{(m)}\) is the realization assigned to
ensemble member \(m\) for that simulation.

The scalar \(q_k\) specifies the final rate of the injection schedule
for monitoring step \(k\); Section~\ref{sec-opt-discrete} defines how
this endpoint determines the full schedule. For a given \(q_k\), the
multiphase-flow simulator advances the state according to
\begin{equation}\phantomsection\label{eq-state-evolution}{
\mathbf{x}_k=\mathcal{M}_k(\mathbf{x}_{k-1},\boldsymbol{\kappa}_k;q_k).
}\end{equation} Here, \(\mathcal{M}_k\) is the simulator over the
interval \([t_{k-1},t_k]\). Relative to the state-evolution equation in
{[}\citeproc{ref-10.1093ux2fgjiux2fggaf176}{13}{]}, \(q_k\) is shown
explicitly because it is the control parameter. The input
\(\mathbf{x}_{k-1}\) is the pressure-saturation state at time
\(t_{k-1}\), when monitoring interval \(k\) begins;
\(\boldsymbol{\kappa}_k\) is the permeability realization used over
\([t_{k-1},t_k]\); and \(\mathbf{x}_k\) is the simulated state at time
\(t_k\), when that interval ends. The simulator also saves pressure and
saturation throughout the interval, denoted by
\(\mathbf{p}_{\mathrm{res},k}\) and \(\mathbf{S}_{\mathrm{res},k}\);
their final saved fields are \(\mathbf{p}_k\) and \(\mathbf{S}_k\).
Section~\ref{sec-pressure-metrics} defines their spatial and saved-time
indices. The governing equations, porosity, rock-fluid parameters, and
JutulDarcy.jl simulator setup are described in
Section~\ref{sec-appendix-physics}.

\begin{figure}[!htb]

\centering{

\includegraphics[width=0.85\linewidth,height=\textheight,keepaspectratio]{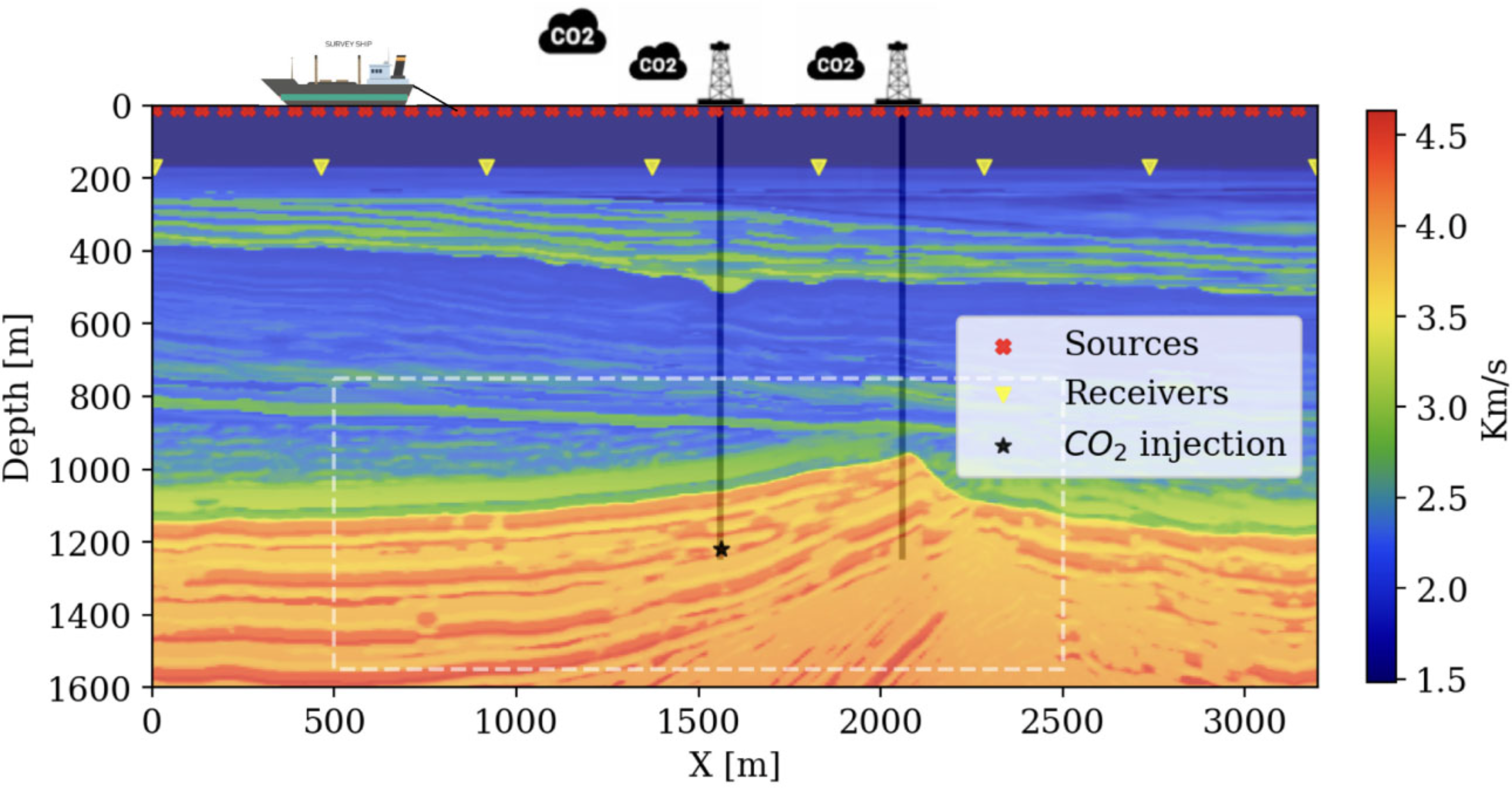}

}

\caption{\label{fig-monitoring-acquisition}Marine monitoring setup,
reproduced from {[}\citeproc{ref-10.1093ux2fgjiux2fggaf176}{13}{]},
Figure 1 (upper panel), under
\href{https://creativecommons.org/licenses/by/4.0/}{CC BY 4.0}; lower
panels are omitted. Red crosses mark seismic sources, yellow triangles
mark receivers, and colors show seismic wavespeed in km/s. The left well
injects CO\(_2\); the right well provides monitoring measurements}

\end{figure}

Let \(\mathbf{y}_k\) denote the monitoring inputs at step \(k\):
imaging-based summary statistics from prestack time-lapse seismic
records, and well-log pressure and CO\(_2\) saturation measurements.
Figure~\ref{fig-monitoring-acquisition} illustrates the seismic
acquisition and well locations in the digital-shadow setup. The summary
statistics are images obtained by migrating time-lapse shot-record
differences, rather than raw seismic traces
{[}\citeproc{ref-10.1093ux2fgjiux2fggaf176}{13}{]}. The observation
model is \begin{equation}\phantomsection\label{eq-observation-model}{
\mathbf{y}_k=\mathcal{H}_k(\mathbf{x}_k)+\boldsymbol{\eta}_k,
}\end{equation} where \(\mathcal{H}_k\) maps the pressure-saturation
state to these processed seismic and well quantities, and
\(\boldsymbol{\eta}_k\) represents measurement noise and modeling error.
The observations through step \(k\) are denoted by
\(\mathbf{y}^{\mathrm{o}}_{1:k}\). State estimation is treated
probabilistically to account for uncertain permeability and incomplete,
noisy observations {[}\citeproc{ref-10.1093ux2fgjiux2fggaf176}{13},
\citeproc{ref-oliver2008inverse}{20}--\citeproc{ref-evensen2009data}{22},
\citeproc{ref-11048629}{29}{]}.

The digital shadow approximates
\(p(\mathbf{x}_k \mid \mathbf{y}^{\mathrm{o}}_{1:k})\) by training a CNF
on simulated state-observation pairs, then conditioning it on the
observed monitoring inputs to generate posterior state samples
{[}\citeproc{ref-10.1093ux2fgjiux2fggaf176}{13},
\citeproc{ref-gahlot2024digitaltwingeologicalcarbon}{14}{]}. Training
and conditioning are repeated at each monitoring update as part of
sequential Bayesian inference
{[}\citeproc{ref-10.1093ux2fgjiux2fggaf176}{13},
\citeproc{ref-cranmer2020frontier}{30}{]}.

In the synthetic validation of
{[}\citeproc{ref-10.1093ux2fgjiux2fggaf176}{13}{]}, observations are
generated from a separate ground-truth flow simulation excluded from
training. Training and validation use the same observation model. The
ground-truth permeability is also used for the injection-strategy
comparison in Figure~\ref{fig-fracture_comparison}.

\begin{figure}[!htb]

\centering{

\includegraphics[width=1\linewidth,height=\textheight,keepaspectratio]{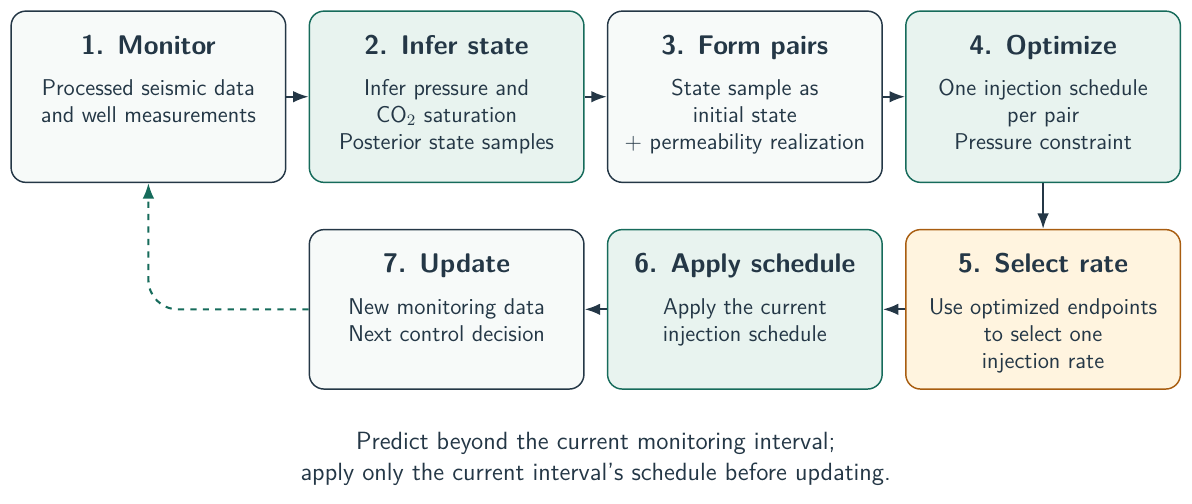}

}

\caption{\label{fig-dtcontrol-cycle}Digital-twin workflow. State samples
initialize reservoir simulations and are paired with permeability
realizations. At \(k=1\), the initialized ensemble enters at operation
3; subsequent steps use posterior samples from monitoring. One
pressure-constrained injection schedule is optimized for each pair, and
statistical rate selection gives the schedule applied during the current
monitoring interval. New monitoring data update the state before the
next control decision. Section~\ref{sec-mpc} gives the initialization,
algorithm, and prediction horizon}

\end{figure}

Figure~\ref{fig-dtcontrol-cycle} summarizes how monitoring and control
form a feedback loop. Posterior samples supply the initial states for
pressure-constrained optimization (Section~\ref{sec-physics-opt}).
Statistical rate selection converts the ensemble of optimized endpoints
into one injection schedule (Section~\ref{sec-rate-selection}). The
current schedule is applied at the well, and new observations update the
state before the next optimization (Section~\ref{sec-mpc}).

\section{Operational Challenges in Pressure-Constrained
Injection}\label{sec-challenges}

CO\(_2\) injection raises reservoir pressure, so injection-rate
selection must account for geomechanical limits associated with fracture
and fault reactivation {[}\citeproc{ref-rutqvist2012geomechanics}{9},
\citeproc{ref-white2014geomechanical}{11}{]}. Pressure exceedance occurs
when the simulated reservoir pressure \(\mathbf{p}_{\mathrm{res}}\) is
greater than the spatially varying pressure limit \(\mathbf{p}_{\max}\).
The flow model does not simulate fracture initiation, so
\(\mathbf{p}_{\mathrm{res}}>\mathbf{p}_{\max}\) is used as the
pressure-limit violation criterion; Section~\ref{sec-physics-opt}
defines \(\mathbf{p}_{\max}\). The simulations do not model CO\(_2\)
leakage or migration beyond the storage complex. The controller
constrains exceedance of \(\mathbf{p}_{\max}\) using either the PoF or
CVaR formulation defined in Section~\ref{sec-physics-opt}. Uncertain
permeability and posterior initial states lead to different predicted
pressures and saturations for the same injection schedule. The
controller optimizes a schedule for each state-permeability pair;
Section~\ref{sec-rate-selection} describes how the resulting endpoints
are used to select one endpoint for monitoring interval \(k\).

\subsection{Balancing Injectivity and Pressure
Exceedance}\label{balancing-injectivity-and-pressure-exceedance}

\begin{figure}

\centering{

\includegraphics[width=0.98\linewidth,height=\textheight,keepaspectratio]{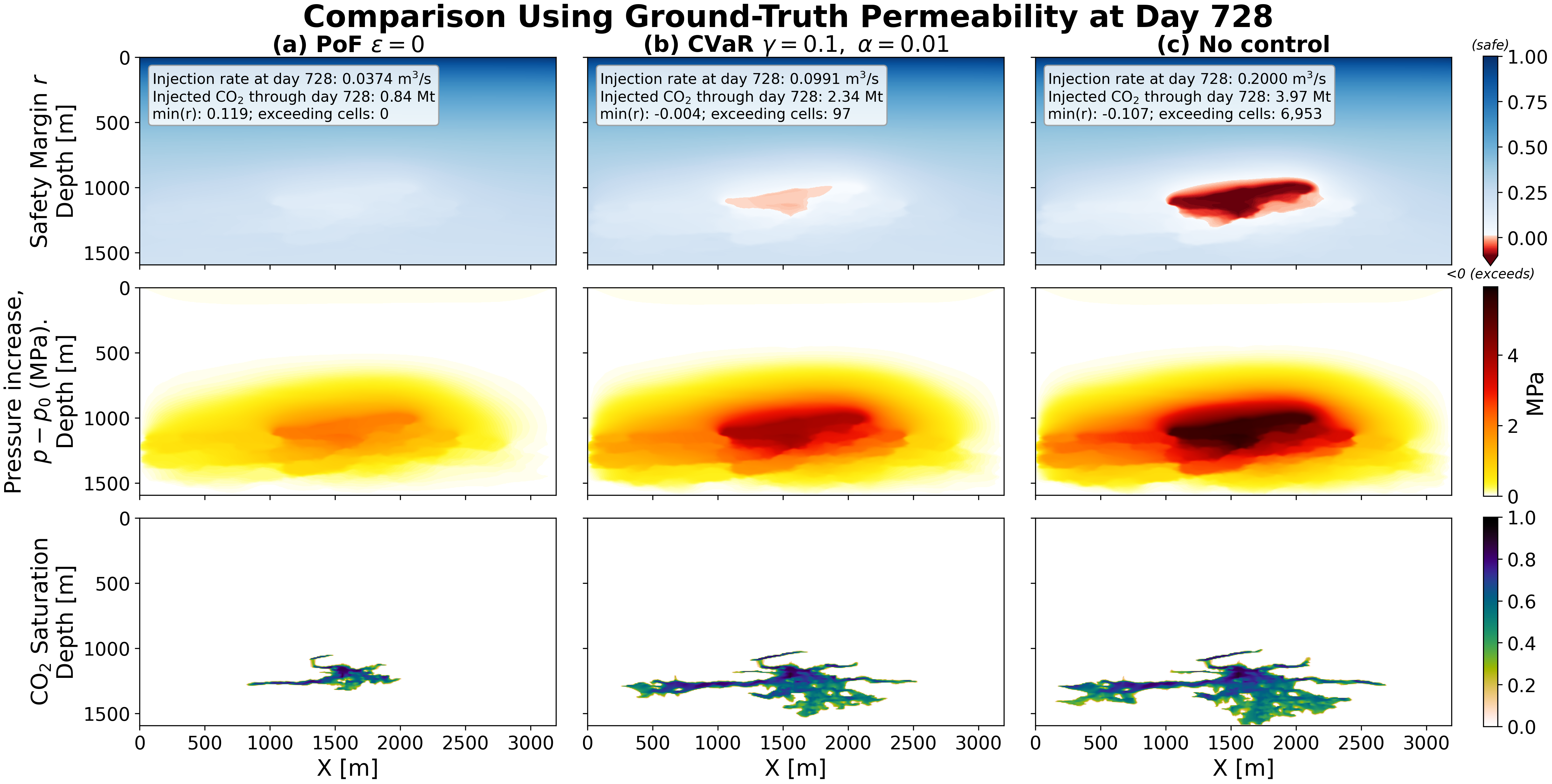}

}

\caption{\label{fig-fracture_comparison}Comparison of three injection
strategies on the same synthetic ground-truth permeability realization
at day 728 after injection begins, during monitoring step 2. Columns
show (a) PoF \(\varepsilon=0\), (b) CVaR \(\gamma=0.1\),
\(\alpha=0.01\), and (c) no control. Text boxes give the injection rate
at day 728, cumulative CO\(_2\) mass injected through day 728, minimum
relative safety margin, and number of cells exceeding the pressure limit
at that time. Top row: relative safety margin \(\mathbf{r}\); negative
values mark pressure exceedance. Middle row: pressure increase
\(\mathbf{p}_{\mathrm{res}}-\mathbf{p}_0\) in MPa. Bottom row: CO\(_2\)
saturation. Each row uses a common color scale across the three cases}

\end{figure}

Figure~\ref{fig-fracture_comparison} compares three injection strategies
on a synthetic ground-truth permeability realization that is excluded
from the optimization ensemble. The comparison is shown at day 728 after
the start of injection, during monitoring step 2. The no-control case
applies a fixed high-rate schedule without a PoF or CVaR constraint and
produces pressure above \(\mathbf{p}_{\max}\) over a broad region. The
top row shows the relative safety margin
\(\mathbf{r}=(\mathbf{p}_{\max}-\mathbf{p}_{\mathrm{res}})/\mathbf{p}_{\max}\).
This dimensionless ratio is positive below the pressure limit, zero at
the limit, and negative above the limit. The middle row shows the
pressure increase \(\mathbf{p}_{\mathrm{res}}-\mathbf{p}_0\) relative to
the initial hydrostatic pressure distribution \(\mathbf{p}_0\). A larger
pressure increase lowers \(\mathbf{r}\) and can produce the
negative-margin regions in the top row. The bottom row shows CO\(_2\)
saturation.

The three columns compare zero permitted exceedance, limited exceedance
severity, and no pressure-exceedance constraint. The PoF
\(\varepsilon=0\) setting yields the lowest selected rate because each
ensemble-member optimization permits no pressure-limit exceedance. At
day 728, \(\mathbf{r}\ge 0\) throughout the displayed ground-truth
field. The representative CVaR case injects more CO\(_2\) while allowing
the localized \(\mathbf{r}<0\) region visible in the top-middle panel.
The no-control case uses the fixed high-rate schedule and produces a
broad \(\mathbf{r}<0\) region. The annotations distinguish the injection
rate at day 728 from the cumulative CO\(_2\) mass injected through that
day. Across these simulations, greater injected mass is accompanied by
higher reservoir pressure and lower safety margins.

Higher injection rates elevate reservoir pressure, heightening the risk
of exceeding the fracture pressure
{[}\citeproc{ref-rutqvist2012geomechanics}{9},
\citeproc{ref-zoback2007reservoir}{31}{]}. Pressure-induced fractures or
fault reactivation may compromise caprock integrity and create pathways
for CO\(_2\) migration {[}\citeproc{ref-rutqvist2012geomechanics}{9},
\citeproc{ref-IEAGHG2011}{32}{]}. Pressure buildup can also drive brine
migration beyond the CO\(_2\) plume
{[}\citeproc{ref-BIRKHOLZER2015203}{8}, \citeproc{ref-Cihan2013}{33}{]}.
U.S. regulations for Class VI wells, used for geological CO\(_2\)
storage, limit injection pressure to prevent fracturing of the confining
zone and fluid movement that endangers underground drinking-water
sources {[}\citeproc{ref-EPA2010UIC}{34}{]}. The practical control goal
is to increase injected CO\(_2\) mass while limiting pressure exceedance
as reservoir pressure and saturation evolve.

\subsection{From Uncertainty to Control}\label{sec-from-uncertainty}

The monitoring formulation in Section~\ref{sec-background} infers
posterior state samples from imaging-based summary statistics and
well-log pressure and CO\(_2\) saturation measurements. The flow
simulations used to generate CNF training data follow the injection
schedules applied during the completed monitoring intervals. The
controller uses the state samples to select the injection-rate endpoint
\(q_k\) for the interval \([t_{k-1},t_k]\). For each \(q_k\) tested by
the optimizer, JutulDarcy.jl solves the immiscible two-phase
mass-conservation and Darcy-flow equations over \([t_{k-1},t_k]\) to
predict pressure and saturation; Section~\ref{sec-appendix-physics}
gives these equations. Section~\ref{sec-physics-opt} states the
optimization of the injection-rate schedule precisely. The controller
must account for permeability uncertainty, posterior-state uncertainty,
and spatial pressure exceedance relative to \(\mathbf{p}_{\max}\).

\begin{figure}

\centering{

\includegraphics[width=1\linewidth,height=\textheight,keepaspectratio]{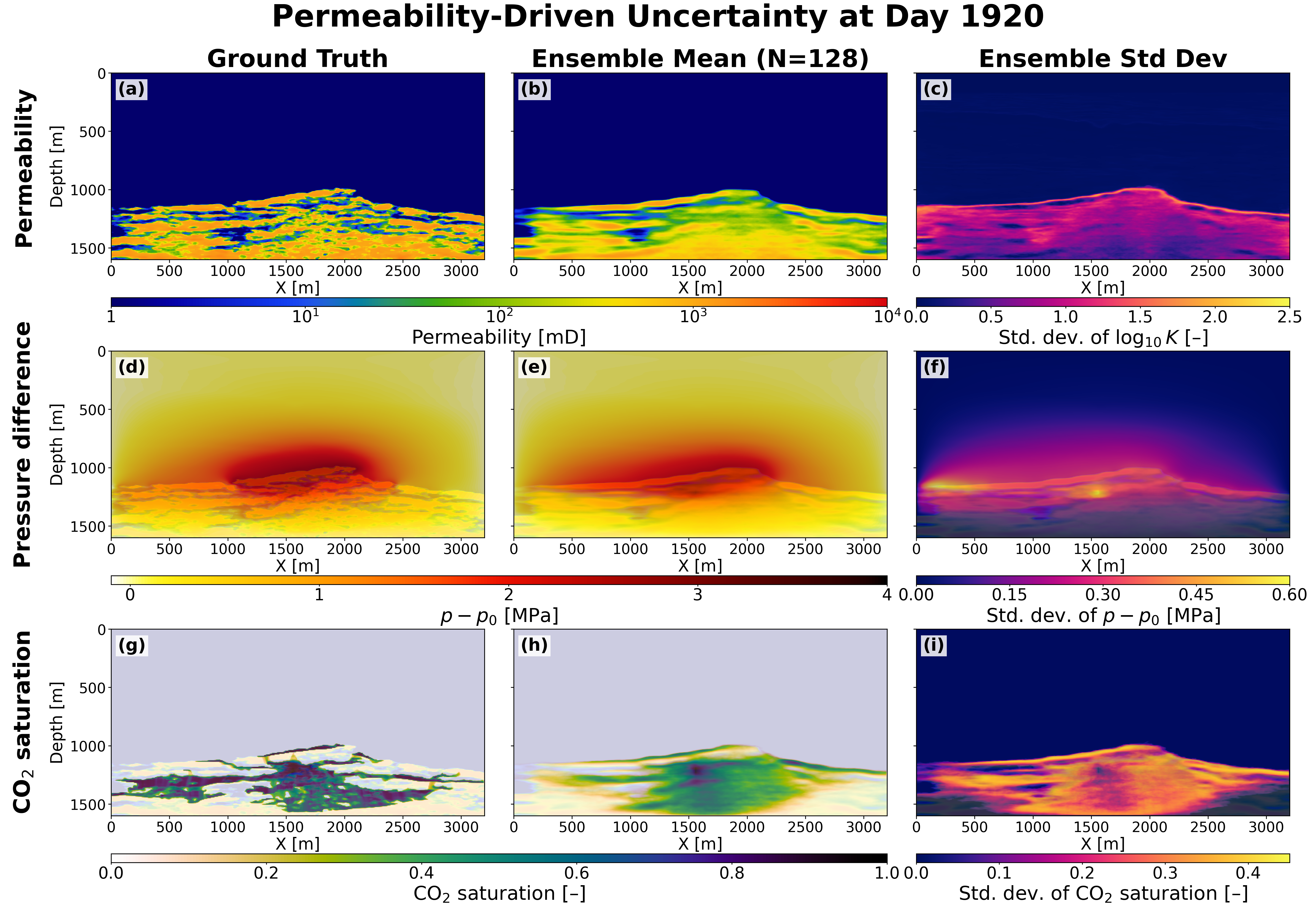}

}

\caption{\label{fig-perm_ensemble}Permeability and simulated reservoir
states after 1920 days (four monitoring intervals) under the same
injection schedule. Columns show the ground-truth realization and its
simulated state, the ensemble mean, and the ensemble standard deviation.
Statistics use the 128 permeability realizations assigned to the first
monitoring step. Rows show permeability, pressure increase
\(\mathbf{p}_{\mathrm{res}}-\mathbf{p}_0\) in MPa, and CO\(_2\)
saturation. Ground-truth and mean permeability use a logarithmic color
scale in mD; the upper-right panel shows the standard deviation of
\(\log_{10}\) permeability}

\end{figure}

Determining the CO\(_2\) injection rate under uncertainty is complicated
by incomplete information {[}\citeproc{ref-caers2011modeling}{18},
\citeproc{ref-oliver2008inverse}{20}{]}. The first source is
\emph{permeability uncertainty}: the true permeability distribution
cannot be directly observed. A permeability realization is one complete
set of permeability values on the reservoir grid. Under the same
injection schedule, different realizations produce different pressure
fields. The permeability ensemble is supplied by an upstream WISE
seismic-inversion procedure that first estimates subsurface velocity
models, \emph{i.e.}, wavespeed distributions inferred from seismic data,
and then converts them to permeability realizations
{[}\citeproc{ref-10.1093ux2fgjiux2fggaf176}{13},
\citeproc{ref-Yin_2024}{35}{]}. The velocity-to-permeability conversion
is described in Appendix D of
{[}\citeproc{ref-10.1093ux2fgjiux2fggaf176}{13}{]} and summarized in
Section~\ref{sec-vel-to-perm}. In Figure~\ref{fig-perm_ensemble}, we
simulate 1920 days of injection using the same schedule for the 128
permeability realizations assigned to the first monitoring step
(Section~\ref{sec-background}). The ensemble mean and standard deviation
show how the permeability patterns, pressure increase, and CO\(_2\)
distribution vary across realizations despite the common injection
schedule.

The second source is \emph{posterior-state uncertainty}. Pressure and
saturation are inferred from seismic data and measurements at wells,
rather than measured at every grid cell. Permeability is a statistical
nuisance parameter: the monitoring problem estimates pressure and
saturation, while uncertain permeability affects their evolution through
the nonlinear flow model. This uncertainty acts as noise in the state
dynamics and need not be Gaussian
{[}\citeproc{ref-10.1093ux2fgjiux2fggaf176}{13}{]}. Seismic noise and
errors in the velocity model used for imaging affect the imaging-based
summary statistics. Well measurements provide direct pressure and
saturation values only at the sampled locations
{[}\citeproc{ref-10.1093ux2fgjiux2fggaf176}{13}{]}. The digital shadow
uses a CNF to represent posterior pressure-saturation distributions
conditioned on imaging-based summary statistics and well-log
measurements {[}\citeproc{ref-10.1093ux2fgjiux2fggaf176}{13}{]}. The
controller receives posterior pressure-saturation samples rather than a
single state estimate.

\begin{figure}

\centering{

\includegraphics[width=1\linewidth,height=\textheight,keepaspectratio]{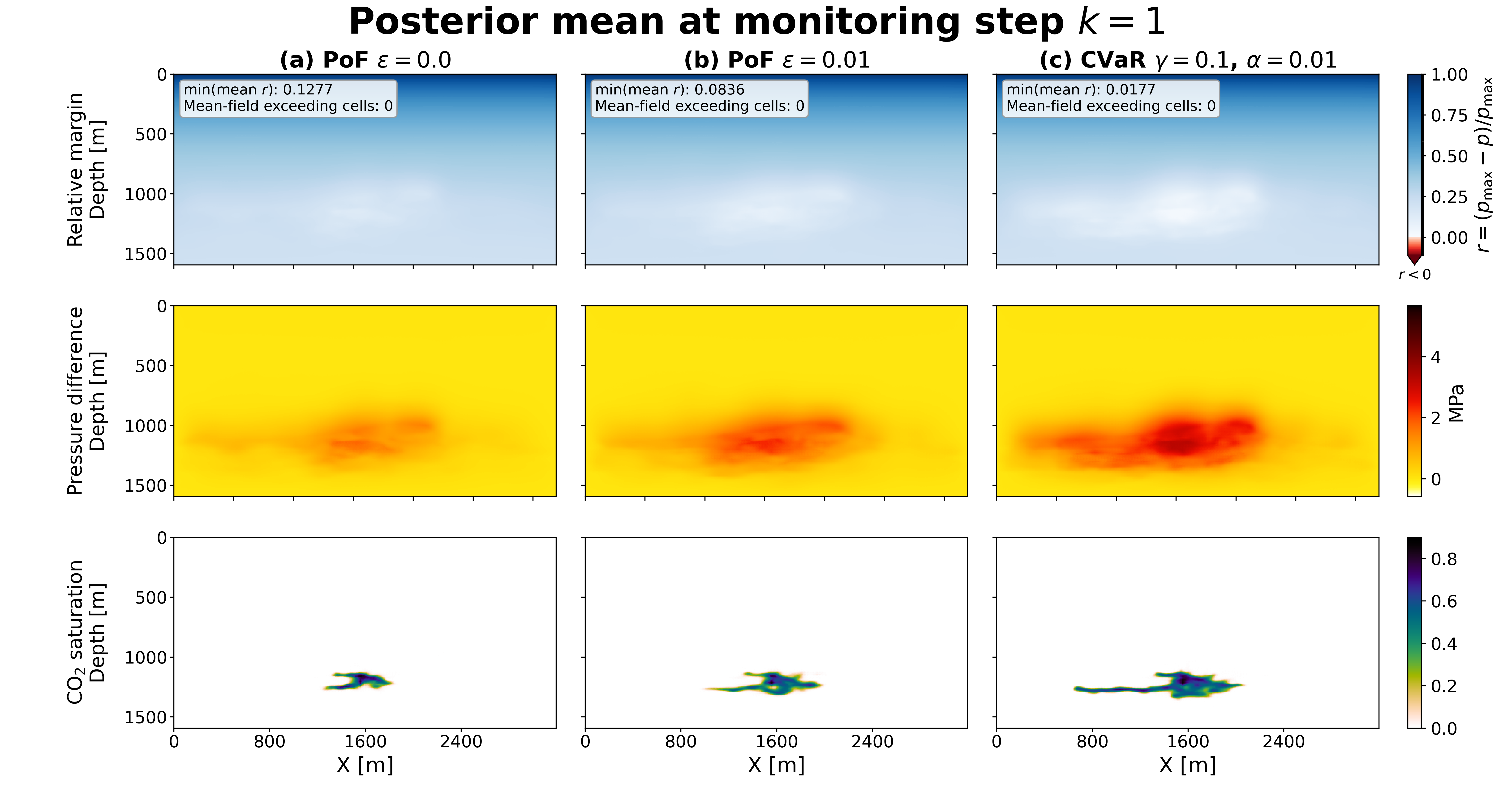}

}

\caption{\label{fig-posterior_pointwise_mean}Posterior means at
monitoring step \(k=1\) (day 480), using \(M=128\) samples per case.
Columns show (a) PoF \(\varepsilon=0.0\), (b) PoF \(\varepsilon=0.01\),
and (c) CVaR \(\gamma=0.1\), \(\alpha=0.01\). Rows show relative safety
margin, pressure difference from the initial hydrostatic pressure (MPa),
and CO\(_2\) saturation. Annotations give the minimum mean margin and
the number of cells with a negative mean margin. Each row uses a common
color scale across cases}

\end{figure}

\begin{figure}

\centering{

\includegraphics[width=1\linewidth,height=\textheight,keepaspectratio]{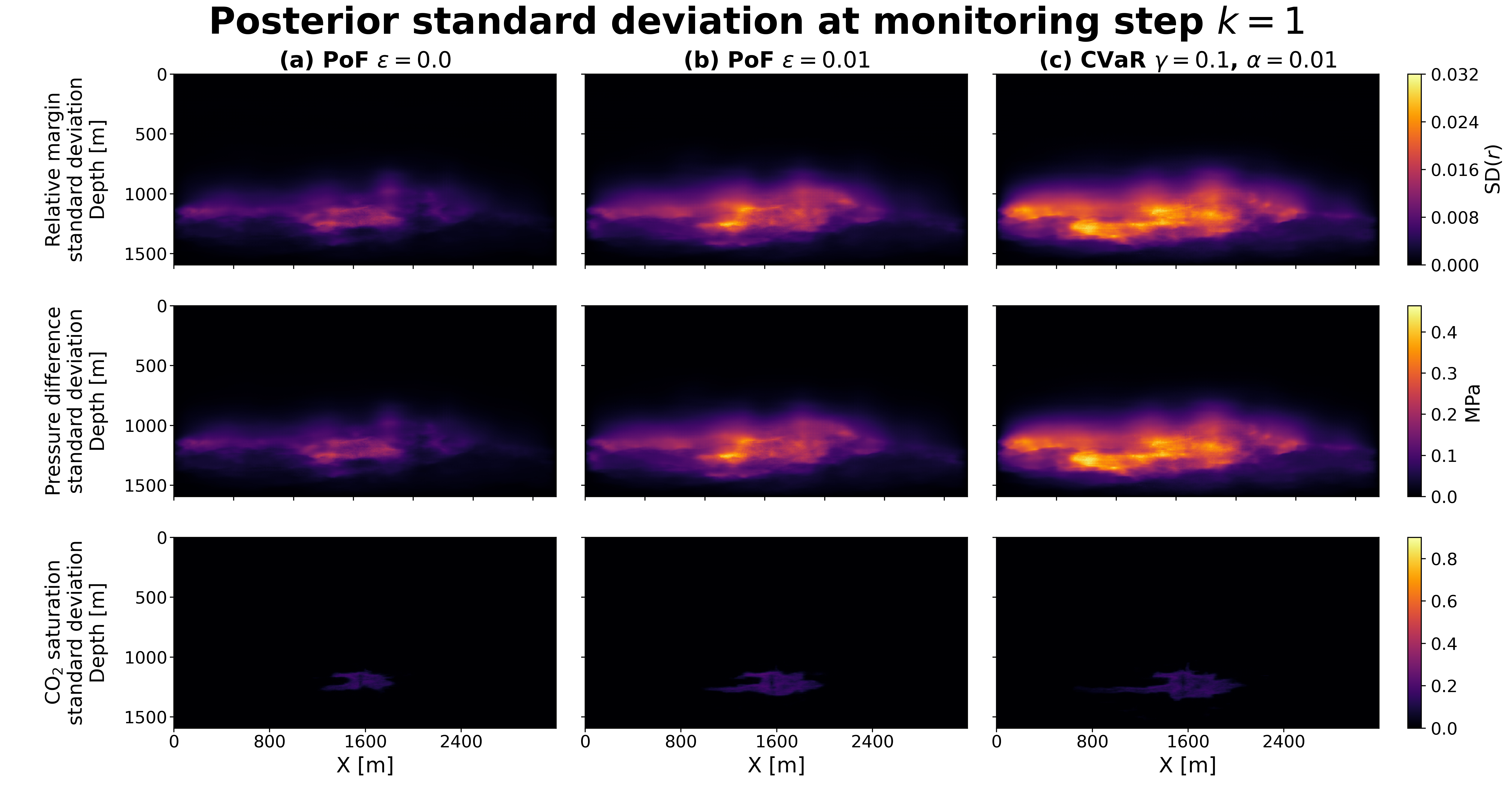}

}

\caption{\label{fig-posterior_pointwise_std}Posterior standard
deviations at monitoring step \(k=1\) (day 480), using \(M=128\) samples
per case. Rows show the standard deviations of relative safety margin,
pressure difference (MPa), and CO\(_2\) saturation. Columns follow
Figure~\ref{fig-posterior_pointwise_mean}; each row uses a common color
scale across cases}

\end{figure}

At monitoring step \(k=1\), the flow simulations for both CNF training
and control optimization start from hydrostatic pressure and randomly
initialized CO\(_2\) saturation. At steps \(k=2,3,4\), each posterior
pressure-saturation sample from the preceding monitoring step is used as
an initial state and paired with a selected permeability realization for
the current step. This pairing keeps the previous posterior-state
uncertainty and adds the permeability uncertainty used in the next
forward simulations. Figure~\ref{fig-posterior_pointwise_mean} and
Figure~\ref{fig-posterior_pointwise_std} show the posterior mean and
standard deviation at monitoring step \(k=1\) for three control cases,
computed separately at each grid cell across \(M=128\) samples. The rows
show relative safety margin, pressure difference from the initial
hydrostatic pressure, and CO\(_2\) saturation. The margin compares
posterior pressure with its local limit, while the pressure difference
shows buildup since injection began. The standard-deviation maps show
pressure uncertainty extending beyond the CO\(_2\) plume. The PoF and
CVaR labels identify the cases; Section~\ref{sec-physics-opt} defines
these metrics before Section~\ref{sec-results} compares them.

The controller also accounts for \emph{spatially distributed pressure
exceedance}. This is a pressure-control requirement, rather than a
separate source of uncertainty: pressure can exceed its local limit even
for a fixed initial state, permeability realization, and injection
schedule. Permeability heterogeneity affects pressure buildup during
injection {[}\citeproc{ref-BIRKHOLZER2015203}{8}{]}. The
pressure-increase maps in Figure~\ref{fig-perm_ensemble} show that
buildup varies spatially and across permeability realizations under the
same injection schedule. To evaluate exceedance, we compare pressure at
each grid cell \((i,j)\) with its limit \(\mathbf{p}_{\max}[i,j]\),
where \(i\) and \(j\) index the horizontal and vertical directions. PoF
bounds how often simulated pressure exceeds this limit, and CVaR bounds
the severity of the largest exceedances. Section~\ref{sec-physics-opt}
specifies \(\mathbf{p}_{\max}\) and defines the temporal discretization,
the PoF and CVaR metrics, and the optimization problem.

\section{Physics-Based Injectivity Control with Pressure-Exceedance
Constraints}\label{sec-physics-opt}

We formulate injectivity control as a simulator-based optimization
problem
{[}\citeproc{ref-biegler2003large}{36}--\citeproc{ref-SimonControl2013}{38}{]}.
For one monitoring step, the decision variable is the scalar endpoint
\(q_k\) of the injection-rate schedule; the six scheduled rates
generated from this endpoint are defined in
Section~\ref{sec-opt-discrete}. The objective is to maximize cumulative
injected CO\(_2\) mass while enforcing either a PoF constraint or a CVaR
constraint on pressure exceedance. Related reservoir-control work
includes waterflood optimization across multiple geological scenarios
{[}\citeproc{ref-vanessen2006robustwaterflooding}{39}{]}, reduced-order
models for well-control optimization
{[}\citeproc{ref-jansen2017reducedorder}{40}{]}, and adjoint-based
constraint handling for compositional reservoir flow
{[}\citeproc{ref-kourounis2014adjoint}{41}{]}. Each posterior
state-permeability pair defines a separate injection-rate optimization,
with the pressure constraint evaluated across reservoir cells and saved
simulation times. The multiphase flow dynamics are simulated with
JutulDarcy.jl {[}\citeproc{ref-Moyner2025}{42}{]}; the governing
equations and reservoir setup are given in
Section~\ref{sec-appendix-physics}. This section first defines the
pressure-exceedance metrics, then presents the single-step optimization
problem.

The injection-rate schedule is optimized, and the well model computes
bottom-hole pressure (BHP), the wellbore pressure at a reference depth
{[}\citeproc{ref-kourounis2014adjoint}{41}{]}. Establishing a BHP limit
requires formation-pressure and well-integrity information
{[}\citeproc{ref-EPA2013WellMonitoring}{43}{]}. Because the model does
not specify a calibrated BHP limit, we report BHP as a post-optimization
diagnostic (Section~\ref{sec-appendix-bhp}).

\subsection{Pressure-Exceedance Constraints}\label{sec-pressure-metrics}

Pressure buildup can affect reservoir permeability and fault stability
as well as caprock integrity
{[}\citeproc{ref-rutqvist2012geomechanics}{9}{]}. We therefore evaluate
pressure exceedance across the reservoir grid, rather than only at the
injection well or caprock.

At each monitoring step \(k\), the digital twin evolves each ensemble
member by running a multiphase flow simulation. The numerical
experiments use \(M=128\) paired state/permeability ensemble members,
matching the posterior ensemble size used by the monitoring component.
Applying Equation~\ref{eq-state-evolution} to member \(m\) gives
\begin{equation}\phantomsection\label{eq-model}{\mathbf{x}_k^{(m)} = \mathcal{M}_{k}\!\big(\mathbf{x}_{k-1}^{(m)},\,\boldsymbol{\kappa}_k^{(m)};\,q_k\big),
\qquad
\boldsymbol{\kappa}_k^{(m)} \sim p(\boldsymbol{\kappa}),
}\end{equation} where the superscript \(m\) identifies one paired
state/permeability ensemble member. The state at the end of monitoring
step \(k\) is
\(\mathbf{x}_k^{(m)}=(\mathbf{p}_k^{(m)},\mathbf{S}_k^{(m)})\). The
simulator also records the within-step pressure and saturation fields
\(\mathbf{p}_{\mathrm{res},k}^{(m)}[i,j,h]\) and
\(\mathbf{S}_{\mathrm{res},k}^{(m)}[i,j,h]\), where the subscript
\(\mathrm{res}\) denotes reservoir-simulator output. Both pressure and
saturation are part of each initial state and are propagated by the
two-phase flow model. Saturation affects phase mobility and the
subsequent pressure field, whereas the PoF and CVaR constraints use
pressure because they enforce the limit \(\mathbf{p}_{\max}\).

Reservoir pressure changes even when the injection rate is constant. We
keep the rate fixed over each control interval and use shorter
simulation time steps to resolve pressure changes within that interval
{[}\citeproc{ref-kourounis2014adjoint}{41}{]}. In the numerical
experiments, each 480-day monitoring step contains six 80-day control
intervals. JutulDarcy is configured to return pressure every eight days,
allowing ten pressure-exceedance evaluations per control interval
without introducing additional rate controls. Thus, each monitoring step
uses \(N_q=6\) rates and \(N_h=60\) saved pressure fields. The indices
\(i=1,\dots,N_x\) and \(j=1,\dots,N_z\) identify finite-volume cells,
and \(h=1,\dots,N_h\) identifies these saved fields. The bracket
notation \([i,j,h]\) denotes the corresponding array entry. The final
saved fields, at \(h=N_h\) and time \(t_k\), give the endpoint state:
\(\mathbf{p}_k^{(m)}[i,j]=\mathbf{p}_{\mathrm{res},k}^{(m)}[i,j,N_h]\)
and
\(\mathbf{S}_k^{(m)}[i,j]=\mathbf{S}_{\mathrm{res},k}^{(m)}[i,j,N_h]\).
Following the concept of safety factors used in structural reliability
analysis {[}\citeproc{ref-melchers2018structural}{44}{]}, we define the
\emph{relative safety margin} at monitoring step \(k\):
\begin{equation}\phantomsection\label{eq-margin}{\mathbf{r}_k^{(m)}[i,j,h]
 = \frac{\mathbf{p}_{\max}[i,j] - \mathbf{p}_{\mathrm{res},k}^{(m)}[i,j,h]}
        {\mathbf{p}_{\max}[i,j]},
}\end{equation} where \(\mathbf{p}_{\mathrm{res},k}^{(m)}[i,j,h]\) is
the simulated pressure for member \(m\) during step \(k\). We set the
pressure limit to \[
\mathbf{p}_{\max}[i,j]=\mathbf{p}_0[i,j]+4\,\mathrm{MPa},
\] where \(\mathbf{p}_0[i,j]\) is the initial hydrostatic pressure at
cell \((i,j)\). For the synthetic Compass-based control simulations, we
set the allowed pressure increase above \(\mathbf{p}_0\) to 4 MPa. This
is comparable in magnitude to the 4--5 MPa restriction discussed by
Verma et al. {[}\citeproc{ref-verma2021geomechanical}{45}{]} for a
saline-aquifer model with an initial pressure of 14.7 MPa.
Section~\ref{sec-pressure-bound} explains the empirical choice and
preliminary zero-injection checks. The 4 MPa increment is a model
setting; determining a site-specific fracture or fault-reactivation
threshold would require in situ stress information and an appropriate
failure criterion {[}\citeproc{ref-rutqvist2012geomechanics}{9},
\citeproc{ref-williams2014bunter}{46},
\citeproc{ref-williams2016captain}{47}{]}. Exceedance identifies a
violation of the specified pressure limit, not simulated fracture
initiation. The limit is fixed across monitoring steps and therefore has
no \(k\) subscript. The normalized margin \(\mathbf{r}_k^{(m)}\) is
dimensionless: \(\mathbf{r}_k^{(m)}[i,j,h]>0\) indicates pressure below
the limit, while \(\mathbf{r}_k^{(m)}[i,j,h]<0\) indicates exceedance.
The exceedance loss is
\begin{equation}\phantomsection\label{eq-loss}{\boldsymbol{\mathcal{L}}_k^{(m)}[i,j,h] = \max\!\bigl(0,\,-\mathbf{r}_k^{(m)}[i,j,h]\bigr),
}\end{equation} which is zero when the pressure is below the pressure
limit and positive when the limit is exceeded.

Each optimization uses either a PoF constraint or a CVaR constraint.
Both metrics use the loss in Equation~\ref{eq-loss} but measure
different properties of pressure exceedance. Let
\(\mathcal{G}=\{(i,j,h): i=1,\dots,N_x,\ j=1,\dots,N_z,\ h=1,\dots,N_h\}\),
with
\(N_{\text{tot}}=N_xN_zN_h=512\times256\times60\approx7.9\times10^6\).
Each tuple \((i,j,h)\in\mathcal{G}\) identifies one grid cell at one
simulator time sample; we refer to it as a \emph{cell-time entry}. PoF
is the fraction of entries for which
\(\boldsymbol{\mathcal{L}}_k^{(m)}[i,j,h]>0\), whereas CVaR averages the
largest values of the same loss. Both metrics are computed separately
for each ensemble member, producing one optimized endpoint \(q_k^{(m)}\)
for each paired state and permeability realization.
Section~\ref{sec-rate-selection} applies the ECDF to these \(M\)
endpoints.

The first metric is the Probability of Failure (PoF). In reliability
analysis, a limit-state function separates acceptable and failed
outcomes {[}\citeproc{ref-melchers2018structural}{44},
\citeproc{ref-DitlevsenMadsen1996}{48}{]}. Here \(\mathbf{r}_k^{(m)}\)
is the limit-state function: \(\mathbf{r}_k^{(m)}=0\) marks the pressure
limit, and \(\mathbf{r}_k^{(m)}<0\) is the pressure-exceedance event.
For ensemble member \(m\) at monitoring step \(k\), PoF is the fraction
of entries in \(\mathcal{G}\) where this event occurs:
\begin{equation}\phantomsection\label{eq-pof}{\mathrm{PoF}_k^{(m)}
 = \frac{1}{N_{\text{tot}}}
   \sum_{(i,j,h)\in\mathcal{G}}
   \mathbf{1}\!\big\{\,\mathbf{r}_k^{(m)}[i,j,h]<0\,\big\}.
}\end{equation} The indicator function \(\mathbf{1}\{\cdot\}\) equals
one when the condition is true and zero otherwise. Because
Equation~\ref{eq-pof} contains indicators, the exact PoF is generally
discontinuous and nondifferentiable with respect to \(q_k\). PoF treats
all violations equally: a cell-time entry with a small negative margin
is counted the same as one with a much larger negative margin. For
example, \(\varepsilon=0.01\) permits at most 1\% of the entries in
\(\mathcal{G}\) to exceed the pressure limit for that ensemble member.

The second metric is the Conditional Value-at-Risk (CVaR), which
accounts for violation severity
{[}\citeproc{ref-RockafellarUryasev2000}{23},
\citeproc{ref-RockafellarUryasev2002}{49}{]}. The \(N_{\text{tot}}\)
cell-time losses from Equation~\ref{eq-loss} are arranged in descending
order: \[
\boldsymbol{\mathcal{L}}_{k,(1)}^{(m)} \ge \cdots \ge
\boldsymbol{\mathcal{L}}_{k,(N_{\text{tot}})}^{(m)}
\] where \(\boldsymbol{\mathcal{L}}_{k,(a)}^{(m)}\) denotes the \(a\)-th
largest loss; \(a\) is a rank index rather than a spatial or temporal
index. At level \(\alpha\), define
\(N_{\alpha}=\lceil\alpha N_{\text{tot}}\rceil\). Then
\begin{equation}\phantomsection\label{eq-cvar}{\mathrm{CVaR}_{\alpha,k}^{(m)}
 = \frac{1}{N_{\alpha}}\sum_{a=1}^{N_{\alpha}} \boldsymbol{\mathcal{L}}_{k,(a)}^{(m)}.
}\end{equation} The parameter \(\alpha \in (0,1]\) selects the tail
fraction. For example, \(\alpha=0.01\) averages the largest 1\% of
losses. The CVaR constraint requires
\(\mathrm{CVaR}_{\alpha,k}^{(m)}\le\gamma\), where \(\gamma\) is the
allowed average loss in the selected tail.

\begin{figure}

\centering{

\includegraphics[width=1\linewidth,height=\textheight,keepaspectratio]{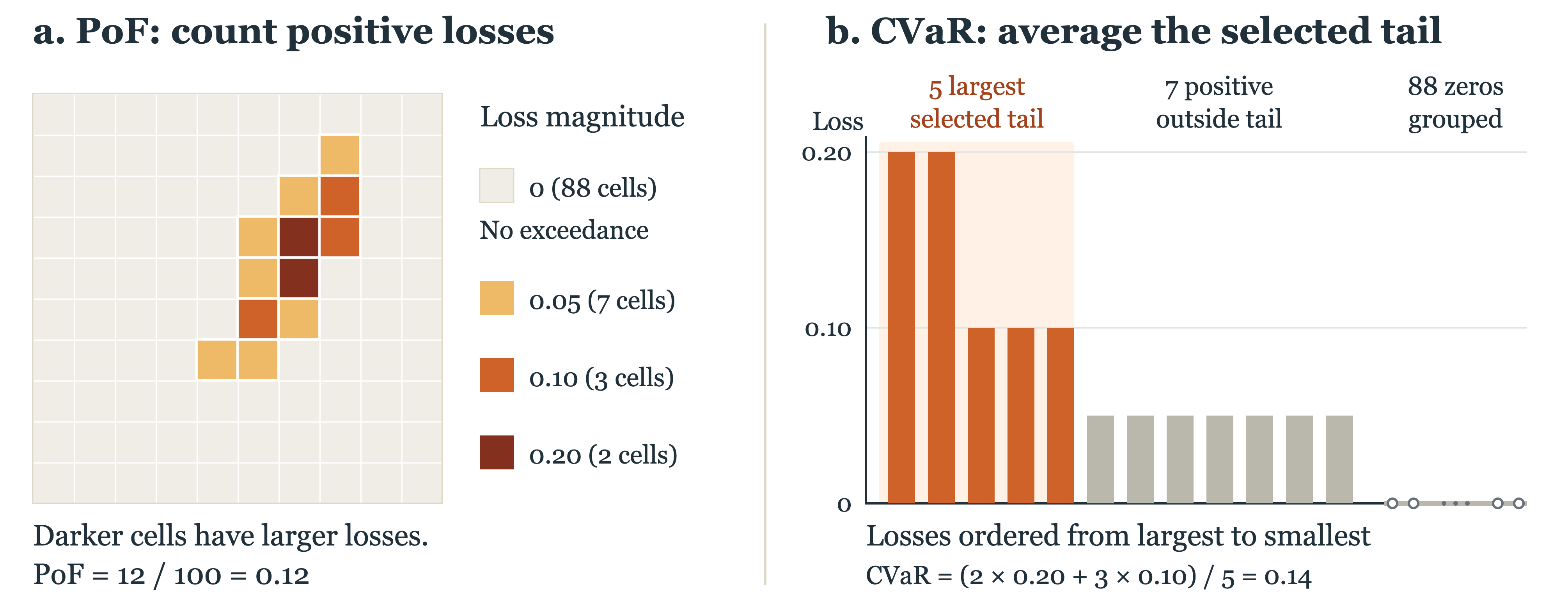}

}

\caption{\label{fig-pof-cvar-conceptual}PoF and CVaR for the same 100
illustrative cell-time losses: 88 zeros, seven values of 0.05, three of
0.10, and two of 0.20. (a) Darker cells have larger losses; PoF counts
all 12 positive losses, giving \(12/100=0.12\). (b) At \(\alpha=0.05\),
the five orange bars form the selected tail, whose mean is
\((2\times0.20+3\times0.10)/5=0.14\). Gray bars show the seven positive
losses outside the tail; the 88 zero losses are grouped on the baseline}

\end{figure}

PoF and CVaR constrain different summaries of the same nonnegative
losses. Setting \(\alpha=\varepsilon\) aligns the CVaR tail fraction
with the permitted PoF exceedance fraction: PoF limits the fraction of
positive losses, whereas CVaR limits the mean of the largest \(\alpha\)
fraction and therefore accounts for violation magnitude
{[}\citeproc{ref-Chaudhuri2022CRIBDO}{50}{]}. When \(\gamma=0\), the
CVaR constraint requires the largest loss to be zero and is stricter
than PoF with \(\varepsilon=\alpha>0\), which permits an \(\alpha\)
fraction of positive losses. Increasing \(\gamma\) permits a nonzero
mean loss in the selected tail and provides a separate severity control
at fixed \(\alpha\). Figure~\ref{fig-pof-cvar-conceptual} illustrates
the distinction between counting positive losses and averaging their
largest values. Section~\ref{sec-first-step-results} isolates this
severity control at fixed \(\alpha\); Section~\ref{sec-results} also
compares the applied schedules and resulting pressure exceedance.

\subsection{Optimization Formulation and
Discretization}\label{sec-opt-discrete}

We replace the discontinuous PoF indicator with a logistic
approximation; \(\tau>0\) controls its transition width around
\(\mathbf{r}=0\). For CVaR, the Rockafellar--Uryasev reformulation
{[}\citeproc{ref-RockafellarUryasev2000}{23}{]} avoids explicit sorting;
it is not a smoothing approximation.
Section~\ref{sec-appendix-surrogates} gives both expressions and their
differentiability properties.

The objective is cumulative injected CO\(_2\) mass. The injection rate
\(q(t)\) is a reference-volume rate, converted to mass rate using the
model's fixed reference density
\(\rho_{\mathrm{ref}}=700\,\mathrm{kg\,m^{-3}}\). Over an injection
duration \(T\), the constrained problem is
\begin{equation}\phantomsection\label{eq-opt}{\begin{aligned}
\max_{q(t)} \quad & \rho_{\mathrm{ref}}\int_{0}^{T} q(t)\,\mathrm{d}t \\
\text{subject to}\quad
& \widehat{\mathrm{PoF}}_{\tau}(q) \le \varepsilon \quad \text{or} \quad \widehat{\mathrm{CVaR}}_{\alpha}(\boldsymbol{\mathcal{L}}(q)) \le \gamma,
\end{aligned}
}\end{equation} The hats denote the logistic PoF approximation
(Equation~\ref{eq-pofhat}) and the Rockafellar--Uryasev CVaR formulation
(Equation~\ref{eq-cvarhat}) in Section~\ref{sec-appendix-surrogates}.
The parameter \(\varepsilon\) is the maximum permitted fraction of
cell-time entries with positive loss, and \(\gamma\) is the maximum
permitted mean loss in the selected CVaR tail.

The scheduled-control discretization uses the \(N_q=6\) rate intervals
introduced above, each with duration \(\Delta t_q=80\) days. Rather than
optimizing six independent rates for one ensemble member, we optimize
only the endpoint \(q_k\). Let \(q_{k,\mathrm{start}}\) denote the rate
at the start of monitoring step \(k\). For the PoF and CVaR control
schedules, we set
\(q_{1,\mathrm{start}}=10^{-4}\,\mathrm{m^3\,s^{-1}}\); later steps
start at the previously selected endpoint. The scheduled injection rate
during rate interval \(n\) is
\begin{equation}\phantomsection\label{eq-rate-ramp}{
\tilde q_n(q_k)=q_{k,\mathrm{start}}+\frac{n-1}{N_q-1}\bigl(q_k-q_{k,\mathrm{start}}\bigr),
\qquad n=1,\dots,N_q.
}\end{equation} Thus, \(\tilde q_1(q_k)=q_{k,\mathrm{start}}\),
\(\tilde q_{N_q}(q_k)=q_k\), and the four intermediate rates are equally
spaced between them. The rate increases or decreases in equal increments
between successive 80-day intervals, starting from
\(q_{k,\mathrm{start}}\). All six rates equal \(q_{k,\mathrm{start}}\)
when \(q_k=q_{k,\mathrm{start}}\). Rutqvist
{[}\citeproc{ref-rutqvist2012geomechanics}{9}{]} recommends gradually
increasing injection while monitoring geomechanical changes; we use
linear interpolation to specify the rate changes.

Optimizing one endpoint requires fewer finite-difference simulations
than optimizing each interval rate independently across the \(M\) pairs.
This restricts the optimization to the linearly interpolated schedules
in Equation~\ref{eq-rate-ramp}. An adjoint implementation would include
pressure-loss derivatives at all \(N_h=60\) saved times per monitoring
step, or 120 times over the two-step prediction horizon in
Section~\ref{sec-mpc}. These derivatives would be propagated backward
through the discretized flow and well equations
{[}\citeproc{ref-kourounis2014adjoint}{41}{]}. Implementation and
verification are left for future work
(Section~\ref{sec-solver-gradients}). For ensemble member \(m\), the
discrete formulation for one monitoring step is
\begin{equation}\phantomsection\label{eq-opt-discrete}{\begin{aligned}
\max_{q_k} \quad & \rho_{\mathrm{ref}}\sum_{n=1}^{N_q} \tilde{q}_n(q_k) \, \Delta t_q \\
\text{subject to}\quad
& \widehat{\mathrm{PoF}}_{\tau,k}^{(m)}(q_k) \le \varepsilon
\quad \text{or} \quad
\widehat{\mathrm{CVaR}}_{\alpha,k}^{(m)}\!\left(\boldsymbol{\mathcal{L}}_k^{(m)}(q_k)\right) \le \gamma,
\end{aligned}
}\end{equation} Rates are expressed in m\(^3\)/s and durations are
converted to seconds when calculating mass. Because
\(\rho_{\mathrm{ref}}\) is a fixed positive constant, maximizing
injected mass and reference volume gives the same constrained optimum.
Solving Equation~\ref{eq-opt-discrete} for each member gives the
optimized endpoints \(\{q_k^{(m)}\}_{m=1}^{M}\) used in
Section~\ref{sec-rate-selection}. Only \(q_k\) is optimized; once it is
chosen, Equation~\ref{eq-rate-ramp} fixes all six scheduled rates. The
finite-difference solver and numerical parameters are described in
Section~\ref{sec-appendix-solver}, and the extension to a multi-step
prediction horizon is described in Section~\ref{sec-mpc}.

\section{Statistical Injection Rate Selection}\label{sec-rate-selection}

Posterior samples of reservoir pressure and CO\(_2\) saturation
represent uncertainty in the reservoir state. Each sample is paired with
a permeability realization to include geological uncertainty. At the
first step, the initialized states described in Section~\ref{sec-mpc}
replace posterior samples. Statistical rate selection uses the resulting
optimized endpoints to choose one injection schedule for the well.

At monitoring step \(k\), Equation~\ref{eq-opt-discrete} is solved for
\(M=128\) paired pressure-saturation states and permeability
realizations using one specified PoF or CVaR parameter choice. This
gives \(M\) optimized endpoints \(\{q_k^{(m)}\}_{m=1}^{M}\), one for
each pair. The injected-mass term increases with \(q_k\); the numerical
solver balances this gain against the selected pressure metric through
the penalty described in Section~\ref{sec-appendix-solver}. A smaller
optimized endpoint gives less injection under the same PoF or CVaR
parameters. The ECDF summarizes how these endpoints vary across pairs,
and the bootstrap measures how the ECDF changes when they are resampled.
The selection rule uses the lower tail of this optimized-endpoint
distribution to choose the endpoint for the next injection schedule
(Section~\ref{sec-mpc}).

\subsection{Empirical CDF and Bootstrap Confidence
Intervals}\label{sec-ecdf-bootstrap}

\begin{figure}[!htbp]

\centering{

\includegraphics[width=0.9\linewidth,height=\textheight,keepaspectratio]{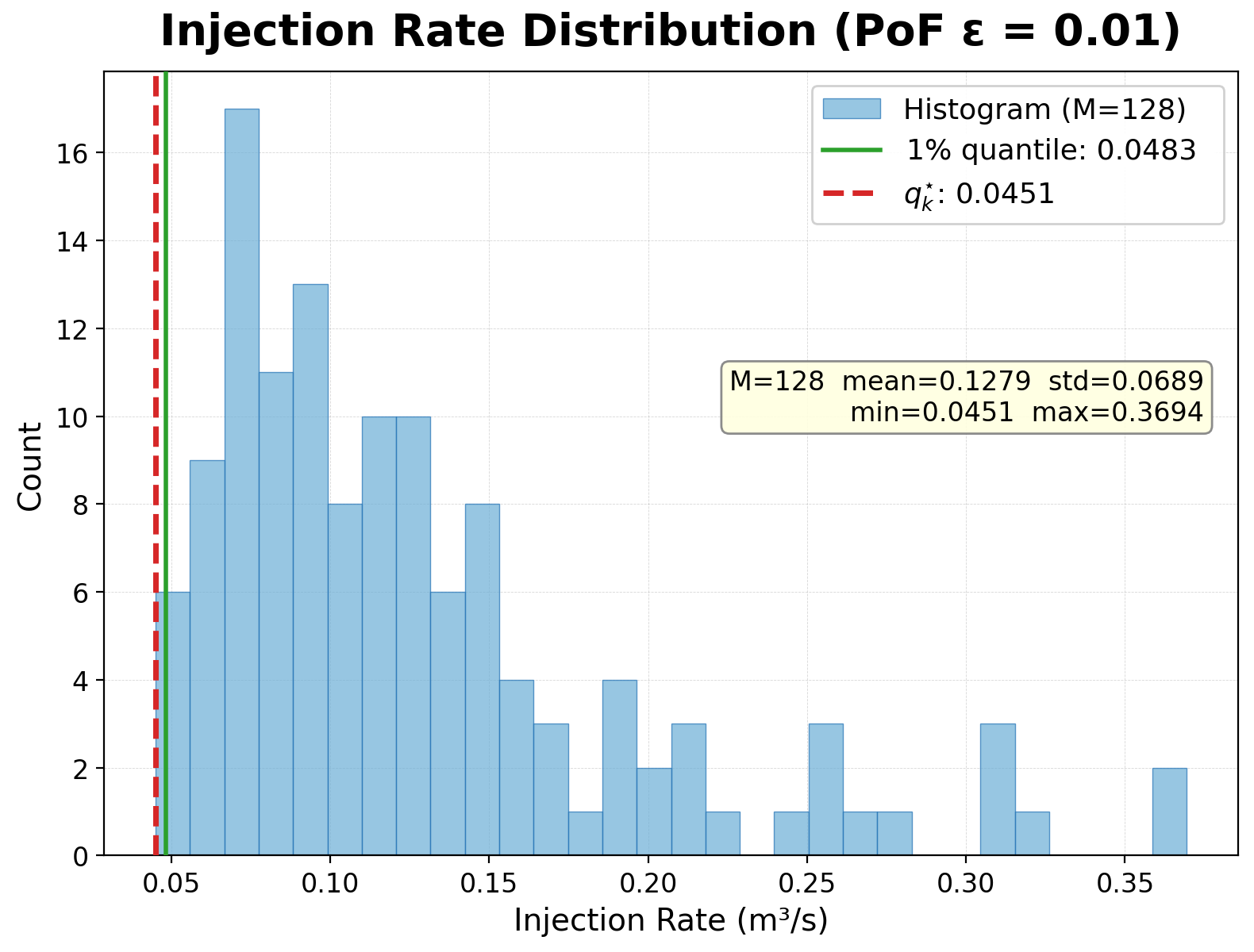}

}

\caption{\label{fig-hist_step1}Distribution of \(M=128\) optimized
injection-rate endpoints for PoF \(\varepsilon=0.01\) at the first
monitoring step. The solid vertical line marks the 1\% quantile point
estimate and the dashed vertical line marks the selected injection-rate
endpoint \(q_k^{\star}\) defined in Section~\ref{sec-rate-choice}. The
inset lists the sample size, sample mean, sample standard deviation,
minimum, and maximum of the optimized endpoints}

\end{figure}

Figure~\ref{fig-hist_step1} shows the 128 optimized endpoints for PoF
\(\varepsilon=0.01\) at the first monitoring step. We first describe
their distribution and sampling uncertainty;
Section~\ref{sec-rate-choice} then defines the rate-selection rule.

Given the \(M\) optimized endpoints at monitoring step \(k\), the
empirical cumulative distribution function (ECDF) is
\begin{equation}\phantomsection\label{eq-cdfemp}{\widehat{F}_{k}(q)=\frac{1}{M}\sum_{m=1}^{M}\mathbf{1}\{q_k^{(m)}\le q\}.
}\end{equation} Here, \(\widehat{F}_k(q)\) is the fraction of pairs with
optimized endpoints \(q_k^{(m)}\le q\). For rate selection, we assume
that pair \(m\) satisfies its pressure constraint for \(q\le q_k^{(m)}\)
and violates it for \(q>q_k^{(m)}\). At a selected rate \(q\), the
fraction of pairs with \(q_k^{(m)}<q\) therefore estimates the
probability of violating the selected pressure constraint: PoF above
\(\varepsilon\) or CVaR above \(\gamma\). An endpoint equal to \(q\) is
counted in the ECDF but is at its feasible limit, not in violation.

Unlike kernel density estimation (KDE), the ECDF uses the observed
endpoints directly and requires no bandwidth or kernel choice
{[}\citeproc{ref-Silverman1986}{51}{]}. It converges uniformly to the
underlying CDF as \(M \to \infty\)
{[}\citeproc{ref-vaart1998asymptotic}{26}{]}. We therefore use the ECDF
without choosing a smoothing parameter for lower-tail rate selection.

The ECDF is computed from \(M=128\) endpoints. We use nonparametric
bootstrap resampling to quantify variation in the ECDF
{[}\citeproc{ref-efron1979bootstrap}{25},
\citeproc{ref-efron1993introduction}{52}{]}. Nonparametric means that
the endpoints are resampled directly, without fitting a normal or
another probability distribution. We generate \(B=10{,}000\) bootstrap
samples. For sample \(b=1,\dots,B\), we draw \(M\) indices
\(I_1^{(b)},\dots,I_M^{(b)}\) independently and with replacement from
\(\{1,\dots,M\}\), with probability \(1/M\) for each index on each draw.
The bootstrap ECDF is
\begin{equation}\phantomsection\label{eq-bootstrap-ecdf}{
\widehat{F}_k^{(b)}(q)
=\frac{1}{M}\sum_{\ell=1}^{M}
\mathbf{1}\!\left\{q_k^{(I_\ell^{(b)})}\le q\right\}.
}\end{equation} Each bootstrap sample contains 128 endpoints drawn with
replacement from the original 128 endpoints. The ECDF is then recomputed
using Equation~\ref{eq-bootstrap-ecdf}. Each resampled endpoint
represents one state-permeability pair. This calculation treats the 128
endpoints as independent observations and measures the variation in the
ECDF caused by resampling the available endpoints.

We use the bootstrap ECDFs to construct confidence intervals for the
unknown CDF of optimized endpoints. At each injection rate \(q\), the
2.5th and 97.5th percentiles of the \(B\) bootstrap ECDF values give an
approximate 95\% confidence interval. Plotting these limits across \(q\)
gives the lower and upper curves \(\widehat{F}_k^{\,\mathrm{lo}}(q)\)
and \(\widehat{F}_k^{\,\mathrm{up}}(q)\) in
Figure~\ref{fig-confidence_cdf}. The confidence intervals are
constructed separately at each \(q\) and are therefore termed
\emph{pointwise}. Section~\ref{sec-rate-choice} uses the upper curve to
account for sampling uncertainty when selecting an injection rate.

\subsection{Selecting the Injection Rate}\label{sec-rate-choice}

The target probability \(p\) specifies the lower-tail fraction used to
select one endpoint from the \(M\) optimized endpoints. Under the
feasibility assumption in Section~\ref{sec-ecdf-bootstrap}, violation
probability refers to the probability across state-permeability pairs of
exceeding the selected PoF or CVaR bound. We use \(p=0.01\) to target
the lower 1\% of the optimized-endpoint distribution. Because
\(0.01M=1.28\) for \(M=128\), this selection depends primarily on the
one or two smallest endpoints. The tolerance \(p\) applies across
state-permeability pairs, whereas \(\varepsilon\), \(\alpha\), and
\(\gamma\) specify the pressure constraint within each pair's
optimization.

\begin{figure}[!htbp]

\centering{

\includegraphics[width=0.9\linewidth,height=\textheight,keepaspectratio]{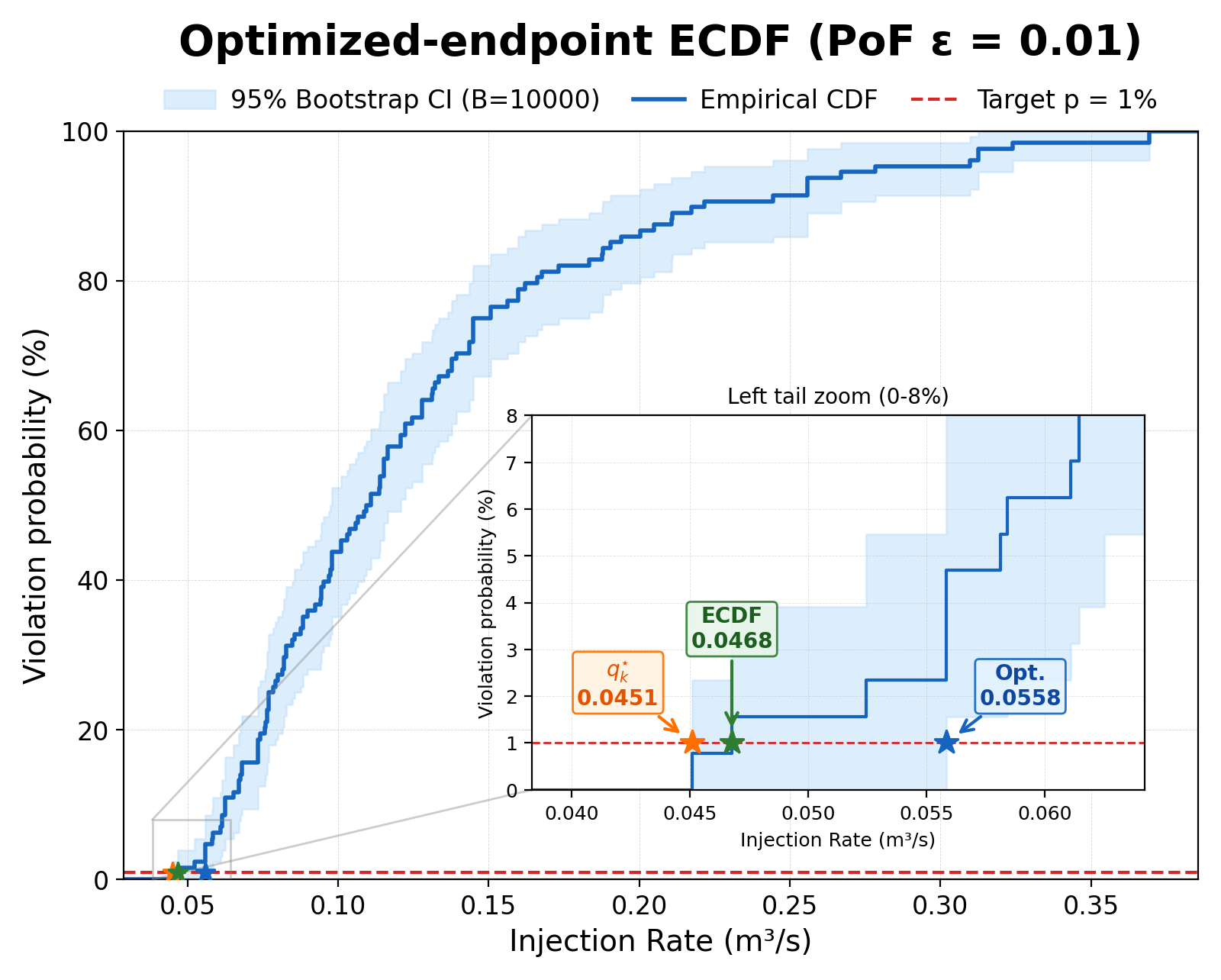}

}

\caption{\label{fig-confidence_cdf}Empirical CDF \(\widehat{F}_k\) with
pointwise 95\% bootstrap confidence intervals for PoF
\(\varepsilon=0.01\). The horizontal axis is the injection-rate endpoint
\(q\) in m\(^3\)/s; the vertical axis is the percentage of optimized
endpoints at or below \(q\). The label ``Violation probability'' uses
the feasibility interpretation in Section~\ref{sec-ecdf-bootstrap},
which distinguishes endpoints below \(q\) from those equal to \(q\). The
dashed horizontal line marks \(p=0.01\). The inset marks the
upper-bound, ECDF, and lower-bound crossings; the upper-bound crossing
gives \(q_k^{\star}\)}

\end{figure}

At probability \(p\), Figure~\ref{fig-confidence_cdf} shows three
crossing rates: \(\widehat q_k^{\,\mathrm{up}}(p)\) for the upper
confidence bound, \(\widehat q_k^{\,\mathrm{ecdf}}(p)\) for the ECDF,
and \(\widehat q_k^{\,\mathrm{lo}}(p)\) for the lower confidence bound.
Each crossing is the first injection-rate value where the corresponding
curve reaches or exceeds \(p\). At each \(q\), the lower and upper
curves are the two limits of the same pointwise 95\% bootstrap
confidence interval. We use the upper-bound crossing to account for
sampling uncertainty when selecting the injection rate. It gives an
endpoint no greater than the ECDF crossing and is therefore conservative
relative to selection from the ECDF alone. At \(p=0.01\), the selected
endpoint is
\begin{equation}\phantomsection\label{eq-qstar}{q_k^{\star} = \widehat q_k^{\,\mathrm{up}}(0.01).
}\end{equation}

Saad et al.~select a CO\(_2\) injection rate by limiting the probability
of excessive pressure at a leaky well
{[}\citeproc{ref-saad2018probabilistic}{53}{]}. Their criterion acts
directly on pressure, whereas our post-optimization selection uses the
optimized endpoints across state-permeability pairs.

\section{Digital-Twin Predictive Control}\label{sec-mpc}

Injection during the current monitoring interval affects pressure in
subsequent intervals. MPC accounts for these future pressure changes
when selecting the current injection schedule and repeats the
optimization after each monitoring update
{[}\citeproc{ref-Rawlings2017MPC}{15},
\citeproc{ref-Mayne2014MPC}{16}{]}.

For monitoring step \(k\), the MPC calculation pairs each initial
pressure-saturation sample at \(t_{k-1}\) with a permeability
realization. At \(k=1\), the state samples use hydrostatic pressure and
randomly initialized CO\(_2\) saturation, as in the CNF training
simulations (Section~\ref{sec-from-uncertainty}). At \(k=2,3,4\), the
initial states are posterior samples from the preceding monitoring step.

For each pair, the optimizer varies injection over \(H\) consecutive
480-day monitoring intervals. We use \(H=2\) to include one look-ahead
interval while limiting simulation cost: the prediction covers the
current interval \([t_{k-1},t_k]\) and the next interval
\([t_k,t_{k+1}]\). The selected PoF or CVaR constraint is evaluated over
the combined cell-time losses from both intervals. Each additional
monitoring interval extends the flow simulation by 480 days, so the
forward-simulation cost grows approximately linearly with \(H\).

The \(H=2\) optimization calculates 12 rates: \(n=1,\ldots,2N_q\)
indexes the rates, and \(h=1,\ldots,2N_h\) indexes the saved pressure
fields. The first six rates are applied at the injection well during
\([t_{k-1},t_k]\). The last six are inputs to the flow simulation over
\([t_k,t_{k+1}]\) but are not applied at the well. At \(t_k\), new
observations update the posterior and a new 12-rate schedule is
optimized over \([t_k,t_{k+2}]\). The controller applies the first six
rates from this new schedule, rather than the last six rates calculated
at \(t_{k-1}\) for \([t_k,t_{k+1}]\). Repeating monitoring, rate
selection, and injection forms the digital-twin feedback loop.

Jansen et al.~use reservoir models to optimize well controls
{[}\citeproc{ref-jansen2008modelbased}{54}{]} and describe closed-loop
reservoir management as repeated data assimilation and well-control
optimization {[}\citeproc{ref-jansen2009closedloop}{55}{]}. Here, CNF
posterior samples from the digital-shadow monitoring method provide the
initial states for optimization after each monitoring update
{[}\citeproc{ref-10.1093ux2fgjiux2fggaf176}{13},
\citeproc{ref-gahlot2024digitaltwingeologicalcarbon}{14}{]}. This
section specifies the prediction horizon and algorithm for the workflow
introduced in Figure~\ref{fig-dtcontrol-cycle}.

The monitoring-control loop consists of seven operations corresponding
to Figure~\ref{fig-dtcontrol-cycle}. At \(k=1\), operation 3 pairs
hydrostatic-pressure and randomly initialized saturation states with
permeability realizations; there is no preceding monitoring update. At
\(k=2,3,4\), operations 1--2 provide the posterior states used in
operation 3.

\begin{enumerate}
\def\labelenumi{\arabic{enumi}.}
\tightlist
\item
  Acquire imaging-based summary statistics and well-log measurements at
  \(t_{k-1}\).
\item
  Train the step-specific CNF on simulated state-observation pairs and
  condition it on the observed imaging-based summary statistics and
  well-log measurements from operation 1 to generate \(M=128\) posterior
  state samples at \(t_{k-1}\).
\item
  Pair each initial pressure-saturation sample with one permeability
  realization selected for the current monitoring step, using the state
  sample to initialize the reservoir simulation.
\item
  Solve Equation~\ref{eq-mpc} separately for each of the \(M\)
  state-permeability pairs using either the PoF or CVaR constraint.
\item
  Apply the ECDF/bootstrap rule in Section~\ref{sec-rate-selection} to
  the \(M\) optimized first-interval endpoints to obtain
  \(q_k^{\star}\).
\item
  Apply the first six scheduled rates over \([t_{k-1},t_k]\).
\item
  Acquire monitoring data at \(t_k\) and repeat for step \(k+1\).
\end{enumerate}

At \(k=1\), the \(M=128\) initial states are
\(\mathbf{x}_0^{(m)}=(\mathbf{p}_0,\mathbf{S}_0^{(m)})\), where
\(\mathbf{p}_0\) is the hydrostatic pressure and \(\mathbf{S}_0^{(m)}\)
is member \(m\)'s randomly initialized saturation. Each state is paired
with one permeability realization \(\boldsymbol{\kappa}_1^{(m)}\). For
\(k=2,3,4\), the CNF supplies posterior samples
\(\widehat{\mathbf{x}}_{k-1}^{(m)}=(\widehat{\mathbf{p}}_{k-1}^{(m)},\widehat{\mathbf{S}}_{k-1}^{(m)})\)
at \(t_{k-1}\) for \(m=1,\ldots,M\)
{[}\citeproc{ref-10.1093ux2fgjiux2fggaf176}{13}{]}. Each posterior state
is paired with one permeability realization
\(\boldsymbol{\kappa}_k^{(m)}\) selected for that step. The permeability
realization remains fixed over the full \(H\)-interval horizon and all
solver evaluations for member \(m\). A new permeability ensemble is
selected at the next monitoring step.

Extending the single-step schedule in Equation~\ref{eq-rate-ramp} to
\(H\) monitoring intervals, the optimizer varies only the horizon-end
rate \(q_k^{\mathrm{end}}\). The \(HN_q\) scheduled rates are obtained
by linear interpolation from the fixed starting rate
\(q_{k,\mathrm{start}}\) to this endpoint:
\begin{equation}\phantomsection\label{eq-mpc-rate-ramp}{
\widetilde q_n(q_k^{\mathrm{end}})
=q_{k,\mathrm{start}}
+\frac{n-1}{HN_q-1}\bigl(q_k^{\mathrm{end}}-q_{k,\mathrm{start}}\bigr),
\qquad n=1,\ldots,HN_q.
}\end{equation} Let
\(\mathcal{G}_H=\{(i,j,h):i=1,\ldots,N_x,\ j=1,\ldots,N_z,\ h=1,\ldots,HN_h\}\)
and \(N_H=N_xN_zHN_h\). Extending Equation~\ref{eq-opt-discrete} over
this horizon gives \begin{equation}\phantomsection\label{eq-mpc}{
\begin{aligned}
\max_{q_k^{\mathrm{end}}} \quad
& \rho_{\mathrm{ref}}\sum_{n=1}^{H N_q} \widetilde q_n(q_k^{\mathrm{end}})\,\Delta t_q \\
\text{subject to} \quad
& \frac{1}{N_H}\sum_{(i,j,h)\in\mathcal{G}_H}
  \sigma\!\left(-\frac{\mathbf{r}_k^{(m)}[i,j,h]}{\tau}\right)
  \le \varepsilon
  \quad \text{(PoF constraint)} \\
\text{or} \quad
& \min_s\left[s+\frac{1}{\alpha N_H}
  \sum_{(i,j,h)\in\mathcal{G}_H}
  \max\!\left(\boldsymbol{\mathcal{L}}_k^{(m)}[i,j,h]-s,0\right)\right]
  \le \gamma
  \quad \text{(CVaR constraint)} \\
& \mathbf{x}_{k+\ell}^{(m)}
  =\mathcal{M}_{k+\ell}\!\left(
    \mathbf{x}_{k-1+\ell}^{(m)},\boldsymbol{\kappa}_k^{(m)};
    \{\widetilde q_n\}_{n=\ell N_q+1}^{(\ell+1)N_q}
  \right),
  \quad \ell=0,\ldots,H-1, \\
& \mathbf{x}_{k-1}^{(m)}=
  \begin{cases}
    (\mathbf{p}_0,\mathbf{S}_0^{(m)}), & k=1, \\
    \widehat{\mathbf{x}}_{k-1}^{(m)}, & k=2,3,4.
  \end{cases}
\end{aligned}
}\end{equation}

The initial condition in Equation~\ref{eq-mpc} uses the initialized
state at \(t_0\) for \(k=1\) and the posterior state at \(t_{k-1}\) for
subsequent steps.

The index \(\ell=0,\ldots,H-1\) identifies the monitoring intervals
within the horizon: \(\ell=0\) is the current interval, and \(\ell=1\)
is the look-ahead interval when \(H=2\). The safety margin
\(\mathbf{r}_k^{(m)}\) and loss \(\boldsymbol{\mathcal{L}}_k^{(m)}\) are
recomputed over this prediction beginning at step \(k\).

The same \(H=2\) horizon is used at all four monitoring steps. At
\(k=4\), the look-ahead simulation covers days 1920--2400, beyond the
four implemented monitoring intervals.

For each ensemble member, the sixth entry of the optimized schedule is
the endpoint of the first 480-day interval;
Section~\ref{sec-rate-selection} denotes this endpoint by \(q_k^{(m)}\).
The ECDF/bootstrap rule selects \(q_k^{\star}\) from these \(M\)
endpoints. This selected endpoint defines the six rates applied during
\([t_{k-1},t_k]\) through the interpolation in
Equation~\ref{eq-rate-ramp}. The remaining six rates are used only in
the look-ahead simulation. After the posterior update at \(t_k\), the
optimizer recalculates all 12 rates for the next horizon.
Section~\ref{sec-results} compares the resulting PoF and CVaR schedules
and their pressure exceedance.

\section{Comparative Analysis of PoF and CVaR
Control}\label{sec-results}

We first compare how the PoF and CVaR parameters change the selected
rate at monitoring step \(k=1\). We then evaluate three cases over all
four monitoring steps using their applied injection schedules,
cumulative injected CO\(_2\) mass, and pressure-limit exceedance on the
held-out permeability realization.

\subsection{First-Step Injectivity
Optimization}\label{sec-first-step-results}

\begin{figure}

\centering{

\includegraphics[width=0.95\linewidth,height=\textheight,keepaspectratio]{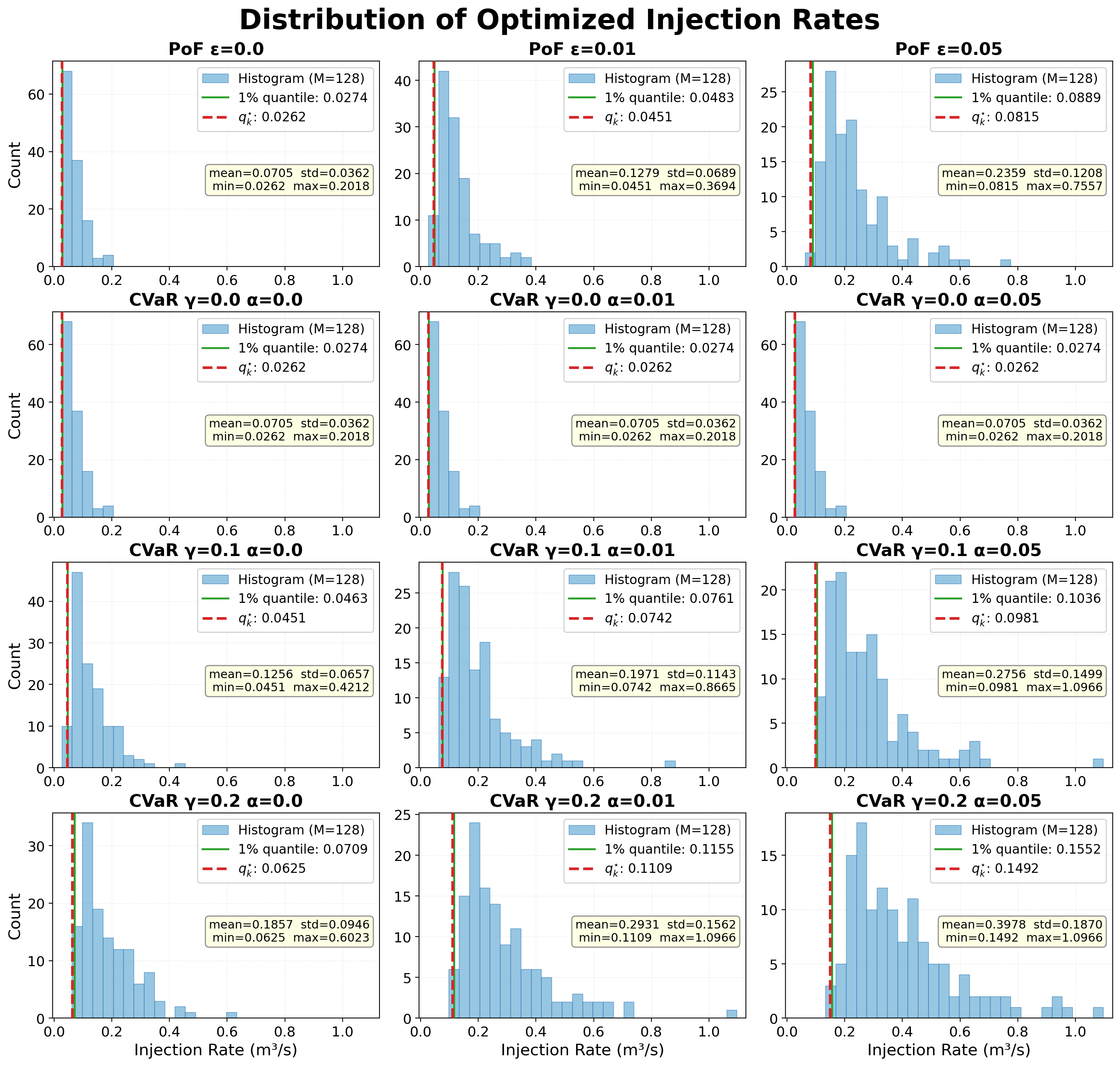}

}

\caption{\label{fig-panel_hist}Distribution of optimized injection rates
for 12 parameter cases, with \(M=128\) rates per case. Row 1 uses PoF
with \(\varepsilon \in \{0.0, 0.01, 0.05\}\). Rows 2--4 use CVaR with
\(\gamma \in \{0.0, 0.1, 0.2\}\); the three columns use
\(\alpha \in \{0.0, 0.01, 0.05\}\). Each panel shows the histogram, the
1\% quantile point estimate, and the selected injection rate
\(q_k^{\star}\) indicated by the dashed vertical line}

\end{figure}

\begin{figure}

\centering{

\includegraphics[width=0.95\linewidth,height=\textheight,keepaspectratio]{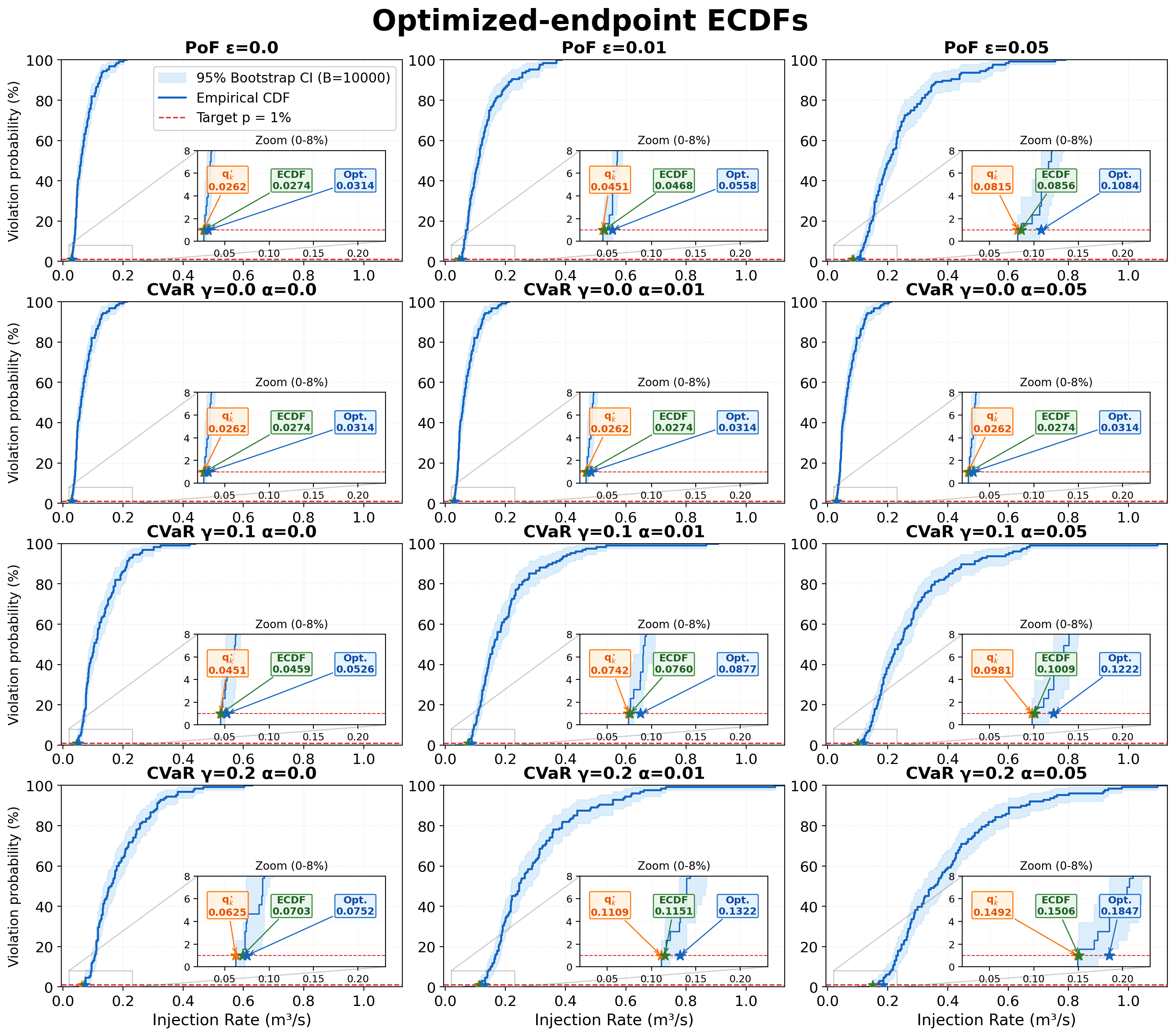}

}

\caption{\label{fig-panel_cdf}Empirical CDFs with pointwise 95\%
bootstrap confidence intervals for the same 12 parameter cases. The
horizontal axis is the injection-rate endpoint \(q\); the vertical axis
shows the cumulative percentage of optimized endpoints, labeled
``Violation probability'' under the feasibility interpretation in
Section~\ref{sec-ecdf-bootstrap}. Each inset shows the lower tail and
marks the upper-bound crossing \(q_k^{\star}\), the ECDF crossing, and
the lower-bound crossing at \(p=0.01\)}

\end{figure}

The experiment design at monitoring step \(k=1\) contains 12 parameter
cases arranged in a \(4\times3\) grid (Figure~\ref{fig-panel_hist} and
Figure~\ref{fig-panel_cdf}), with \(M=128\) state-permeability pairs in
each case. The first row uses PoF with
\(\varepsilon\in\{0.0,0.01,0.05\}\); these values permit at most 0\%,
1\%, or 5\% of the cell-time entries in \(\mathcal{G}_H\) to exceed the
pressure limit for one ensemble member. Rows two through four use CVaR
with \(\gamma\in\{0.0,0.1,0.2\}\), and the columns use
\(\alpha\in\{0.0,0.01,0.05\}\); Section~\ref{sec-appendix-surrogates}
explains the numerical convention for cases labeled \(\alpha=0.0\). The
parameter \(\alpha\) selects the fraction of largest normalized losses
included in the tail average, whereas \(\gamma\) bounds that average.
For example, \(\gamma=0.2\) permits a mean normalized loss of at most
0.2 in the selected tail. An individual loss of 0.2 corresponds to
pressure 20\% above its local limit.

Across the PoF row, \(\varepsilon\) varies; across each CVaR row,
\(\alpha\) varies at fixed \(\gamma\). The columns with
\(\alpha=\varepsilon=0.01\) and 0.05 compare PoF and CVaR at matched
fractions of cell-time entries. Within each CVaR column, varying
\(\gamma\) changes the permitted mean severity without changing the tail
fraction \(\alpha\). These comparisons test the distinction between
exceedance fraction and tail severity described in
Section~\ref{sec-pressure-metrics}.

Within the PoF row, increasing \(\varepsilon\) from 0 to 0.05 raises
\(q_k^\star\) from 0.0262 to 0.0815 m\(^3\)/s because the constraint
permits more cell-time exceedances. Within the CVaR row with
\(\gamma=0.1\), increasing \(\alpha\) from 0.01 to 0.05 raises
\(q_k^\star\) from 0.0742 to 0.0981 m\(^3\)/s: the mean-loss limit
remains fixed, but the average includes a larger tail fraction. All
three \(\gamma=0\) CVaR cases give \(q_k^\star=0.0262\) m\(^3\)/s
because a zero mean of the largest nonnegative losses requires all
losses to be zero.

At the matched fraction \(\alpha=\varepsilon=0.01\), PoF gives
\(q_k^\star=0.0451\) m\(^3\)/s, while CVaR gives 0.0262, 0.0742, and
0.1109 m\(^3\)/s for \(\gamma=0\), 0.1, and 0.2, respectively. CVaR with
\(\gamma=0\) therefore selects a lower rate than PoF at the same
fraction, consistent with Section~\ref{sec-pressure-metrics}. Increasing
\(\gamma\) permits higher selected rates without changing \(\alpha\).
These results demonstrate the separate severity control provided by
\(\gamma\), in addition to the tail-fraction choice. We next compare
three settings from this grid over four 480-day monitoring intervals.

\subsection{Cross-Case Comparative
Performance}\label{cross-case-comparative-performance}

We carry three cases forward to compare a zero-exceedance reference with
PoF and CVaR at a matched 1\% fraction. PoF \(\varepsilon=0.0\) permits
no cell-time exceedance and serves as the strict controlled reference.
PoF \(\varepsilon=0.01\) permits at most 1\% of the cell-time entries
for each ensemble member to exceed the pressure limit. CVaR
\(\alpha=0.01\), \(\gamma=0.1\) averages the largest 1\% of normalized
losses and limits their mean to 0.1. Thus, \(\alpha=\varepsilon=0.01\)
compares a limit on the exceedance fraction with a limit on mean
severity in the corresponding tail. The no-control case uses a high-rate
schedule without a pressure-exceedance constraint.

The selected rates maintain the ordering PoF (\(\varepsilon=0.0\)) \(<\)
PoF (\(\varepsilon=0.01\)) \(<\) CVaR (\(\alpha=0.01\), \(\gamma=0.1\))
at all four monitoring steps (see Section~\ref{sec-appendix-extended}).
For these settings, allowing a mean loss of 0.1 in the CVaR tail gives
higher selected rates than either prohibiting exceedance or limiting its
fraction to 1\%.

For PoF \(\varepsilon=0.0\), the ECDFs at steps 2--4 include only pairs
for which the solver returned a feasible endpoint;
Section~\ref{sec-appendix-extended} reports the counts and exclusions.
The other two cases retain all 128 pairs at every step.

\begin{figure}

\centering{

\includegraphics[width=0.98\linewidth,height=\textheight,keepaspectratio]{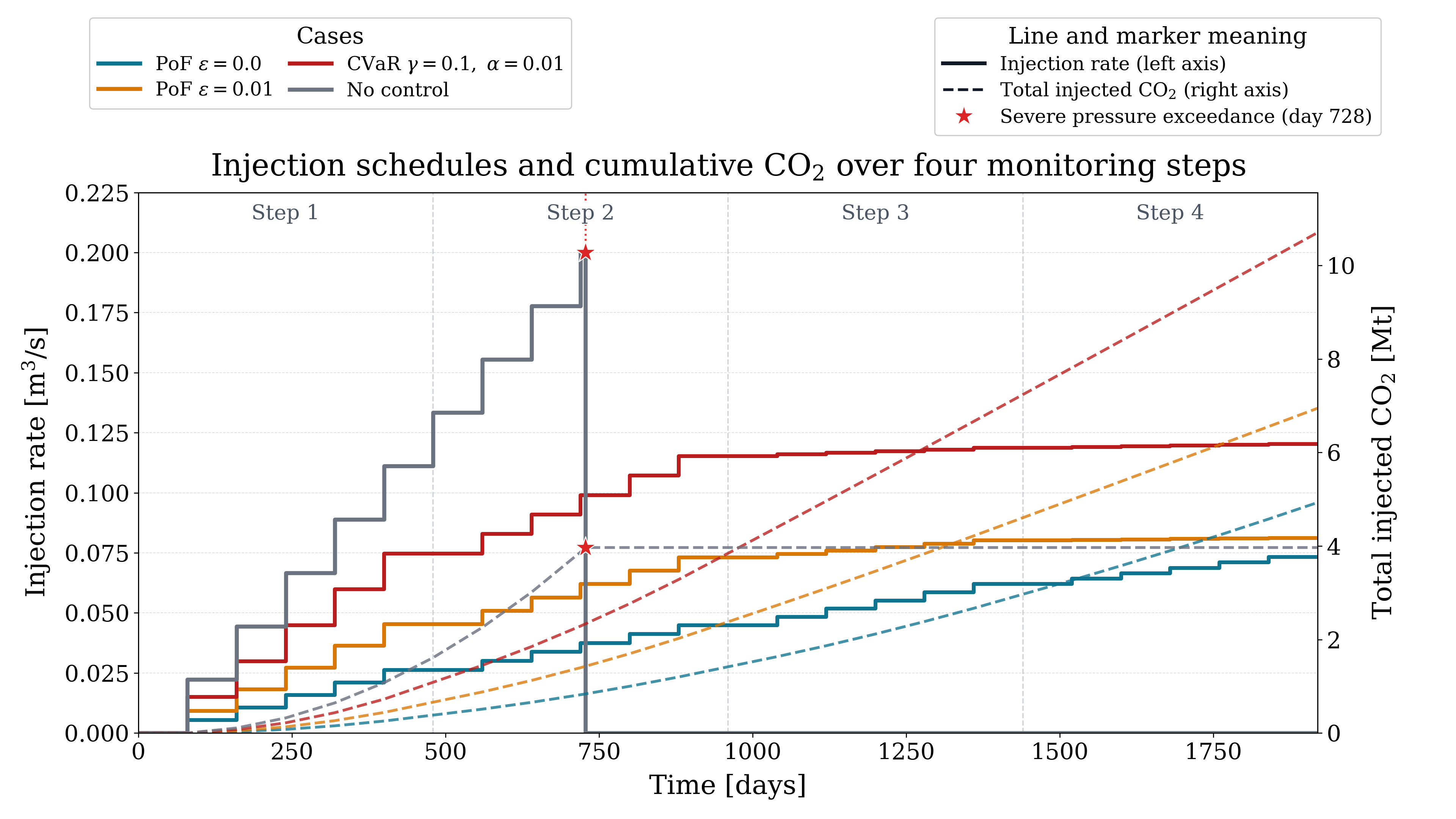}

}

\caption{\label{fig-injection-schedule}Applied injection rates (solid
lines, left axis) and cumulative injected CO\(_2\) mass (dashed lines,
right axis) over four 480-day monitoring intervals. Red stars mark the
rate and cumulative mass at the no-control shutdown on day 728,
triggered by severe pressure exceedance (at least 10\% above the local
pressure limit in one cell). The three controlled cases continue through
day 1920}

\end{figure}

Figure~\ref{fig-injection-schedule} shows the applied rates and
cumulative injected CO\(_2\) mass. At day 1920, PoF \(\varepsilon=0.0\),
PoF \(\varepsilon=0.01\), and CVaR \(\alpha=0.01\), \(\gamma=0.1\) have
injected 4.93, 6.95, and 10.71 Mt, respectively. The no-control schedule
is stopped at day 728 with 3.97 Mt injected. Thus, the three controlled
schedules inject 0.96, 2.98, and 6.74 Mt more than the stopped
no-control case. The no-control run stops at the first eight-day output
with severe pressure exceedance, when pressure in any cell is at least
10\% above its local limit (\(\min_{i,j}\mathbf{r}[i,j,h]\le-0.1\)).

\begin{figure}[!htbp]

\centering{

\includegraphics[width=0.98\linewidth,height=\textheight,keepaspectratio]{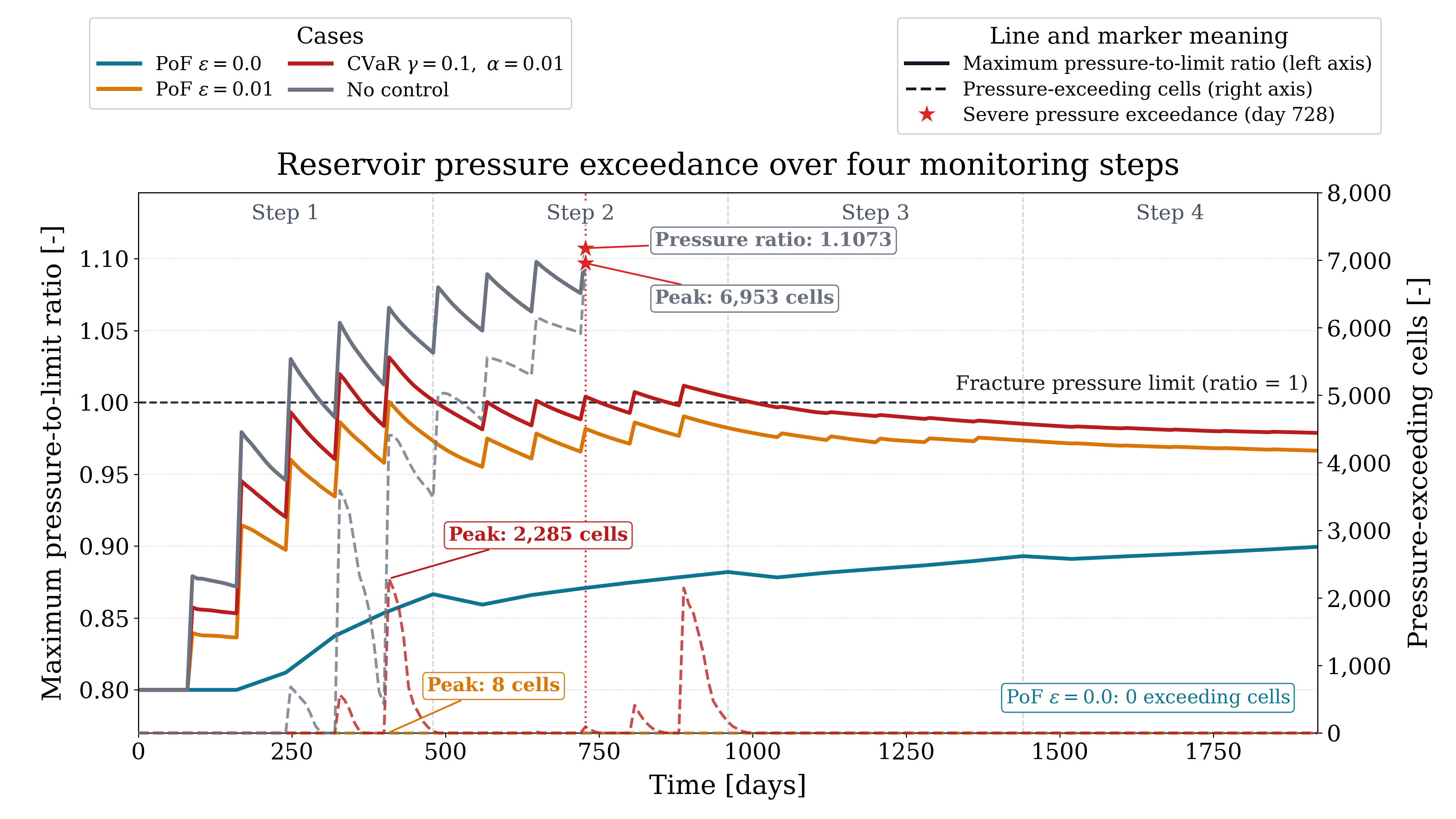}

}

\caption{\label{fig-pressure-exceedance-trajectory}Ground-truth pressure
exceedance over four monitoring steps. Solid lines show the maximum
pressure-to-limit ratio over grid cells,
\(\max_{i,j} p_{\mathrm{res}}/p_{\max}\), on the left axis; the
horizontal line at one marks the pressure limit. Dashed lines show the
number of pressure-exceeding cells at each saved output on the right
axis. Red stars mark the no-control shutdown on day 728: a maximum
pressure ratio of 1.1073 (left axis) and 6,953 pressure-exceeding cells
(right axis). The dotted vertical line marks the shutdown time}

\end{figure}

Figure~\ref{fig-pressure-exceedance-trajectory} shows the corresponding
pressure-limit exceedance on the same ground-truth permeability
realization. PoF \(\varepsilon=0.0\) remains below the pressure limit
and has no pressure-exceeding cells. PoF \(\varepsilon=0.01\) reaches a
peak of 8 pressure-exceeding cells, whereas CVaR \(\alpha=0.01\),
\(\gamma=0.1\) reaches 2,285. At the no-control shutdown, 6,953 cells
exceed the pressure limit and the maximum pressure-to-limit ratio is
1.1073. Together, Figure~\ref{fig-injection-schedule} and
Figure~\ref{fig-pressure-exceedance-trajectory} show that the selected
CVaR setting permits greater cumulative injection by allowing pressure
exceedance while constraining its severity.

\section{Conclusion}\label{sec-conclusion}

The digital twin links state estimation, injection-schedule
optimization, and statistical rate selection. Each state-permeability
pair defines one optimization that balances cumulative injected CO\(_2\)
mass against pressure exceedance using either PoF or CVaR. The ECDF and
bootstrap combine the optimized endpoints into one rate decision. The
first monitoring step uses initialized states; subsequent steps use
posterior pressure-saturation samples. MPC predicts pressure over the
current and following 480-day intervals, applies only the current
schedule, and repeats the optimization after monitoring.

The first-step comparisons demonstrate the different roles of exceedance
fraction and severity. At the matched fraction
\(\alpha=\varepsilon=0.01\), CVaR with \(\gamma=0\) selects a lower rate
than PoF. Increasing \(\gamma\) permits higher selected rates at the
same \(\alpha\). CVaR therefore provides a separate bound on tail-mean
severity, whereas PoF bounds the fraction of pressure-exceeding
cell-time entries.

On the held-out permeability realization, PoF \(\varepsilon=0.0\), PoF
\(\varepsilon=0.01\), and CVaR \(\alpha=0.01\), \(\gamma=0.1\) inject
4.93, 6.95, and 10.71 Mt over four monitoring steps, respectively. PoF
\(\varepsilon=0.0\) has no pressure-exceeding cells at the saved times;
the other two cases reach peak counts of 8 and 2,285. These results show
the injection-exceedance trade-off for the selected parameters, rather
than a general advantage of one constraint over the other.

The numerical validation uses a two-dimensional synthetic reservoir, one
injection well, fixed monitoring locations, and linearly interpolated
rate schedules. Field application would require geomechanically
calibrated pressure limits and a well-specific BHP limit; the reported
BHP histories are diagnostics, not a compliance assessment. Larger
ensembles and checks of the endpoint-feasibility assumption are needed
to assess lower-tail rate selection. Extensions include
three-dimensional models, multiple wells, and adjoint gradients for
independently optimized interval rates. Flow surrogates would also
require validation of pressure extrema and exceedance losses before use
in control.

\appendix

\section{Multiphase Flow Model and Reservoir
Setup}\label{sec-appendix-physics}

The reservoir simulations solve an immiscible two-phase flow problem
consisting of supercritical CO\(_2\) and brine in a porous medium. The
governing equations are mass conservation for each phase coupled with
Darcy's law for the phase velocities
{[}\citeproc{ref-aziz1979petroleum}{56}, \citeproc{ref-Lie2019}{57}{]}:
\begin{equation}\phantomsection\label{eq-mass-conservation}{\frac{\partial (\phi \rho_\ell S_\ell)}{\partial t} + \nabla \cdot (\rho_\ell \mathbf{v}_\ell) = \rho_\ell \hat{q}_\ell, \qquad \ell \in \{\text{CO}_2,\, \text{brine}\},
}\end{equation} where \(\phi\) is porosity, \(\rho_\ell\) is phase
density, \(S_\ell\) is phase saturation satisfying
\(S_{\text{CO}_2} + S_{\text{brine}} = 1\), \(\hat{q}_\ell\) is a
source/sink term representing injection or production, and the phase
velocity is given by
\[\mathbf{v}_\ell = -\frac{k_{r\ell}(S_\ell)}{\mu_\ell} \boldsymbol{\kappa} \, (\nabla p_\ell - \rho_\ell \mathbf{g}),\]
with \(\boldsymbol{\kappa}\) the absolute permeability tensor,
\(k_{r\ell}\) the relative permeability of phase \(\ell\), \(\mu_\ell\)
the phase viscosity, \(p_\ell\) the phase pressure, and \(\mathbf{g}\)
the gravitational acceleration vector. These equations are solved
numerically using the open-source JutulDarcy.jl software
{[}\citeproc{ref-Moyner2025}{42},
\citeproc{ref-jutuldarcy_software}{58}{]}, a fully differentiable
high-performance reservoir simulator based on automatic differentiation.

The reservoir model is based on the North Sea Compass benchmark
{[}\citeproc{ref-Jones2012}{28}{]}, representing a vertical
cross-section of a saline aquifer with heterogeneous channelized
permeability. The domain spans 3200 m horizontally and 1600 m in depth,
discretized on a \(512 \times 256\) grid with spatial resolution
\(\Delta x = \Delta z = 6.25\) m, yielding approximately
\(1.3 \times 10^5\) cells. The high-permeability storage formation lies
between approximately 800 m and 1600 m depth, with a single CO\(_2\)
injection well on its left side. All simulations use the same porosity
values. The interior reservoir cells and the top boundary use
\(\phi=0.25\). The simulator assigns \(\phi=10^8\) to padding cells on
the two lateral boundaries and the deepest boundary. This numerical
padding limits pressure buildup at the outer edges of the finite grid.
The low-permeability caprock above the storage formation provides the
seal that prevents upward CO\(_2\) migration.

\subsection{Velocity-to-Permeability Conversion}\label{sec-vel-to-perm}

The WISE framework {[}\citeproc{ref-Yin_2024}{35}{]} samples posterior
wavespeed models conditioned on baseline seismic data. Each wavespeed
sample is converted to one permeability realization by applying the
nonlinear mapping from Appendix D of
{[}\citeproc{ref-10.1093ux2fgjiux2fggaf176}{13}{]} at every grid cell.
Wavespeeds above \(4.0\) km/s represent clean sandstones with
permeability between 1600 and 3000 mD. Wavespeeds between \(3.5\) and
\(4.0\) km/s represent dirty sands with permeability between 10 and 1600
mD, while lower wavespeeds represent shale with low permeability. The
sandstone branches of the mapping also include a spatially smoothed
random factor. Applying this conversion to the posterior wavespeed
samples produces the permeability ensemble used by the flow simulations.

\section{Optimization Formulations for PoF and
CVaR}\label{sec-appendix-surrogates}

The exact PoF in Equation~\ref{eq-pof} contains a discontinuous
indicator, and the sorted-tail definition of CVaR in
Equation~\ref{eq-cvar} requires the losses to be ranked. During
optimization, we use a logistic approximation for PoF and the
Rockafellar--Uryasev reformulation for CVaR. The equations below use the
one-step set \(\mathcal{G}\) and size \(N_{\mathrm{tot}}\) from
Section~\ref{sec-physics-opt}. Here, the finite sample consists of the
\(N_{\mathrm{tot}}\) cell-time losses for one ensemble member. In the
\(H\)-step MPC problem, \(\mathcal{G}\) and \(N_{\mathrm{tot}}\) are
replaced by \(\mathcal{G}_H\) and \(N_H\) from Equation~\ref{eq-mpc}.

For PoF, we replace the indicator function with a logistic sigmoid
\(\sigma(\cdot)\):
\begin{equation}\phantomsection\label{eq-pofhat}{\widehat{\mathrm{PoF}}_{\tau,k}^{(m)}
 = \frac{1}{N_{\text{tot}}}
   \sum_{(i,j,h)\in\mathcal{G}}
   \sigma\!\Bigl(-\frac{\mathbf{r}_k^{(m)}[i,j,h]}{\tau}\Bigr),
\qquad
\sigma(u)=\frac{1}{1+e^{-u}}.
}\end{equation} The parameter \(\tau>0\) controls the width of the
transition around \(r=0\). For \(r\ne0\), \(\sigma(-r/\tau)\) approaches
the indicator \(\mathbf{1}\{r < 0\}\) as \(\tau \to 0\); at \(r=0\), the
sigmoid equals \(1/2\) for every \(\tau\). A larger \(\tau\) gives a
smoother transition but a less accurate approximation of the exact
exceedance count.

For CVaR, we use the Rockafellar-Uryasev (RU) reformulation
{[}\citeproc{ref-RockafellarUryasev2000}{23},
\citeproc{ref-RockafellarUryasev2002}{49}{]}, which represents the tail
average through minimization over an auxiliary threshold \(s\):
\begin{equation}\phantomsection\label{eq-cvarhat}{\widehat{\mathrm{CVaR}}_{\alpha,k}^{(m)}
 = \min_{s\in\mathbb{R}}
   \Biggl[
     s+\frac{1}{\alpha N_{\text{tot}}}
      \sum_{(i,j,h)\in\mathcal{G}}
      \max\!\bigl(\boldsymbol{\mathcal{L}}_k^{(m)}[i,j,h]-s,\,0\bigr)
   \Biggr].
}\end{equation} The auxiliary variable \(s\) is the tail threshold. For
a fixed \(s\), \(\max(\boldsymbol{\mathcal{L}}-s,0)\) retains the part
of each loss above that threshold. Minimizing over \(s\) places the
threshold at the selected tail and returns its average loss. This
reformulation does not smooth finite-sample CVaR: for a fixed loss
vector, the bracketed expression is convex and piecewise linear in
\(s\), with nondifferentiable points where \(s\) equals a sampled loss.
The minimized CVaR value is convex with respect to the loss values
{[}\citeproc{ref-RockafellarUryasev2000}{23}{]}. Changes in which losses
enter the tail can create nondifferentiable points with respect to
\(q_k\). Convexity in the loss values does not establish convexity with
respect to \(q_k\) after flow simulation.

When \(\alpha N_{\mathrm{tot}}\) is not an integer,
Equation~\ref{eq-cvarhat} gives fractional weight to the loss at the
tail boundary, whereas the reported sorted-tail value in
Equation~\ref{eq-cvar} uses
\(N_\alpha=\lceil\alpha N_{\mathrm{tot}}\rceil\). Because
Equation~\ref{eq-cvarhat} requires \(\alpha>0\), cases labeled
\(\alpha=0.0\) are evaluated with the lower bound
\(\alpha_{\min}=10^{-6}\). They therefore approximate the extreme upper
tail rather than evaluate CVaR at \(\alpha=0\). With \(H=2\) and
\(N_H\approx1.57\times10^7\), this lower bound uses approximately the 16
largest cell-time losses.

\section{Projected Gradient Descent Solver}\label{sec-appendix-solver}

For each state-permeability pair, we solve the scalar horizon-end rate
problem in Equation~\ref{eq-mpc} with projected gradient descent and
backtracking line search {[}\citeproc{ref-NumericalOptim}{59}{]}. Hard
constraints and soft penalties can be enabled separately. The numerical
experiments use both for the selected metric, either PoF or CVaR.

\subsection{Penalized Objective and
Constraints}\label{penalized-objective-and-constraints}

In addition to the constrained formulations presented earlier, we employ
a penalized objective for the numerical search. For a fixed ensemble
member \(m\), its mass-unit form is
\begin{equation}\phantomsection\label{eq-penalty}{
\begin{aligned}
\min_{q_k^{\mathrm{end}} \ge 0}\quad
\mathcal{J}(q_k^{\mathrm{end}})
={}&-\rho_{\mathrm{ref}}\sum_{n=1}^{HN_q} \widetilde q_n(q_k^{\mathrm{end}})\,\Delta t_q \\
&+\lambda_{\mathrm{pof}}\,
\phi_{\beta_{\mathrm{pof}}}\!\big(\widehat{\mathrm{PoF}}_{\tau,k}^{(m)}(q_k^{\mathrm{end}})-\varepsilon\big) \\
&+\lambda_{\mathrm{cvar}}\,
\phi_{\beta_{\mathrm{cvar}}}\!\big(\widehat{\mathrm{CVaR}}_{\alpha,k}^{(m)}(q_k^{\mathrm{end}})-\gamma\big).
\end{aligned}
}\end{equation} The first term is negative cumulative injected CO\(_2\)
mass. A PoF optimization includes the PoF penalty and sets
\(\lambda_{\mathrm{cvar}}=0\); a CVaR optimization includes the CVaR
penalty and sets \(\lambda_{\mathrm{pof}}=0\). The corresponding hard
constraint rejects rates with PoF above \(\varepsilon\) or CVaR above
\(\gamma\). Among feasible rates, the soft penalty balances injected
mass against the value of that same metric. The penalty coefficients and
numerical settings are listed in Table~\ref{tbl-solver-params}.

The selected penalty uses the shifted softplus function
\[\phi_{\beta}(x)
 = \operatorname{softplus}_{\beta}(x)
   - \operatorname{softplus}_{\beta}(0),
\qquad
\operatorname{softplus}_{\beta}(x)
 = \frac{1}{\beta}\log\!\big(1 + e^{\beta x}\big),\] where \(x\) is
either \(\widehat{\mathrm{PoF}}_\tau-\varepsilon\) or
\(\widehat{\mathrm{CVaR}}_\alpha-\gamma\). Softplus is a smooth
approximation to \(\max(x,0)\); increasing \(\beta>0\) sharpens its
transition near \(x=0\). Subtracting
\(\operatorname{softplus}_{\beta}(0)=\log(2)/\beta\) sets the penalty to
zero at the constraint boundary without changing its derivative. The
shifted function is negative for \(x<0\) and positive for \(x>0\).
Retaining its negative values allows the penalty to favor smaller metric
values even below the hard-constraint threshold.

\begin{longtable}[]{@{}
  >{\raggedright\arraybackslash}p{(\linewidth - 4\tabcolsep) * \real{0.3000}}
  >{\raggedleft\arraybackslash}p{(\linewidth - 4\tabcolsep) * \real{0.2700}}
  >{\raggedright\arraybackslash}p{(\linewidth - 4\tabcolsep) * \real{0.4300}}@{}}
\caption{Parameters of the projected-gradient solver. Initial guesses
are not applied injection
rates.}\label{tbl-solver-params}\tabularnewline
\toprule\noalign{}
\begin{minipage}[b]{\linewidth}\raggedright
Quantity
\end{minipage} & \begin{minipage}[b]{\linewidth}\raggedleft
Value
\end{minipage} & \begin{minipage}[b]{\linewidth}\raggedright
Notes
\end{minipage} \\
\midrule\noalign{}
\endfirsthead
\toprule\noalign{}
\begin{minipage}[b]{\linewidth}\raggedright
Quantity
\end{minipage} & \begin{minipage}[b]{\linewidth}\raggedleft
Value
\end{minipage} & \begin{minipage}[b]{\linewidth}\raggedright
Notes
\end{minipage} \\
\midrule\noalign{}
\endhead
\bottomrule\noalign{}
\endlastfoot
Ensemble size \(M\) & 128 & Paired pressure-saturation states and
permeability realizations per parameter choice \\
Prediction horizon \(H\) & 2 & Twelve 80-day rate intervals; 120
pressure samples \\
PoF transition scale \(\tau\) & 0.05 & Dimensionless; controls how
sharply \(\sigma(-r/\tau)\) changes near \(r=0\) \\
PoF penalty scale \(\lambda_{\mathrm{pof}}\) & \(5.95\times10^{11}\) kg
& Weights the shifted-softplus PoF penalty \\
CVaR penalty scale \(\lambda_{\mathrm{cvar}}\) & \(2.10\times10^{12}\)
kg & Weights the shifted-softplus CVaR penalty \\
Softplus sharpness \(\beta_{\mathrm{pof}},\beta_{\mathrm{cvar}}\) & 50,
50 & Dimensionless; larger values sharpen the transition near \(x=0\) \\
Initial horizon-end guess \((q_k^{\mathrm{end}})^{(0)}\) & 0.14
m\(^3\)/s (hard PoF); 0.20 m\(^3\)/s (other runs) & \(0.7\) scales the
initial rate guess, not PoF: \(0.7\times0.20=0.14\) m\(^3\)/s \\
Initial line-search step \(s_0\) & 0.15 (PoF), 0.20 (CVaR) & Reused from
the previous accepted step after backtracking \\
Backtracking search & cubic, 15 trials & Library-managed cubic
backtracking; no fixed \(\rho\) is specified \\
Fallback step & 0.001 & Alternative update size tried if backtracking
fails \\
\end{longtable}

\subsection{Gradients and Projection Step}\label{sec-solver-gradients}

The derivative of \(\mathcal{J}\) with respect to \(q_k^{\mathrm{end}}\)
is estimated by finite differences, requiring two forward simulations
per derivative estimate. After each update, a negative endpoint is
replaced by zero:
\[q_k^{\mathrm{end}} \leftarrow \max(q_k^{\mathrm{end}},0).\] This
projection enforces nonnegative rates; the pressure constraints are
checked separately.

The scalar parameterization requires perturbing only
\(q_k^{\mathrm{end}}\). If every interval rate were optimized
independently, finite differences would require additional forward
simulations for each rate. Adjoint gradients could provide derivatives
for all interval rates without a separate forward perturbation per rate
{[}\citeproc{ref-kourounis2014adjoint}{41}{]}. An adjoint implementation
for \(\mathcal{J}\) would include pressure-term derivatives at all
\(N_h=60\) saved times per monitoring step, or \(HN_h=120\) over the
\(H=2\) horizon, and propagate sensitivities backward through the
discretized flow and well equations. It would also need a treatment of
the nondifferentiable terms described in
Section~\ref{sec-appendix-surrogates} and verification of the resulting
injection-rate derivatives. These implementation and verification steps
are left for future work.

\subsection{Backtracking Line Search}\label{backtracking-line-search}

Given the normalized descent direction
\(d=-\nabla \mathcal{J}(q_k^{\mathrm{end}})/\|\nabla \mathcal{J}(q_k^{\mathrm{end}})\|_{\infty}\),
we apply a cubic backtracking line search to find a step size \(s\) that
sufficiently decreases the objective. The line search begins with the
case-specific initial step size \(s_0\) in Table~\ref{tbl-solver-params}
and uses cubic interpolation/backtracking, rather than a manually fixed
contraction factor, until the Armijo sufficient decrease condition is
satisfied:
\[\mathcal{J}(q_k^{\mathrm{end}} + s\,d) \le \mathcal{J}(q_k^{\mathrm{end}}) + c\,s\,\nabla\mathcal{J}(q_k^{\mathrm{end}})^\top d,\]
where \(c \in (0,1)\) is the Armijo parameter. The implementation
permits at most 15 backtracking trials and then tries a small fallback
step if needed.

\subsection{Initialization and Practical
Details}\label{initialization-and-practical-details}

The applied starting rates are defined in
Section~\ref{sec-opt-discrete}. The horizon-end rate is initialized with
the solver guesses in Table~\ref{tbl-solver-params}, and the line search
determines the accepted update size.

For the control example based on the North Sea Compass model, each
forward simulation of multiphase flow on the approximately
\(1.3\times 10^5\)-cell grid requires about 6--7 minutes. Projected
gradient descent with backtracking line search typically converges in
10--15 outer iterations. Each outer iteration uses 6--8 forward
simulations: two for finite-difference gradient computation, three to
five for line search, and one to evaluate the constraint metric at the
updated iterate. This gives roughly 60--120 forward simulations per
state-permeability pair. The \(M=128\) pairs are optimized as
independent jobs on Georgia Tech's PACE Phoenix cluster using the SLURM
scheduler; each job used one node with dual Intel Xeon Gold 6226R
processors and 64 GB of allocated memory, requiring about 8--12 hours of
wall-clock time per pair.

\section{Pressure-Limit Selection and BHP
Diagnostics}\label{sec-appendix-pressure-bhp}

\subsection{Selection and Interpretation of the Pressure
Limit}\label{sec-pressure-bound}

Published pressure-increase restrictions and fault-reactivation
thresholds depend on reservoir conditions and the failure mechanism. The
following examples provide context for the 4 MPa pressure increment used
here. Verma et al. {[}\citeproc{ref-verma2021geomechanical}{45}{]}
discuss a 4--5 MPa pressure-increase restriction to avoid unwanted
caprock deformation in a reservoir model with an initial pore pressure
of 14.7 MPa. For the Bunter Sandstone, Williams et al.
{[}\citeproc{ref-williams2014bunter}{46}{]} estimate that a 3.3--3.9 MPa
pressure increase at 1000 m depth may reactivate an optimally oriented
pre-existing fault, depending on the failure criterion. For the Captain
Sandstone, Williams et al. {[}\citeproc{ref-williams2016captain}{47}{]}
estimate approximately 5 MPa under normal or transitional
normal/strike-slip conditions, but approximately 1.5 MPa for susceptible
faults under strike-slip conditions.

We considered pressure limits approximately 3--5 MPa above the initial
hydrostatic pressure and chose 4 MPa for the Compass-based control
simulations. Preliminary zero-injection checks used permeability
realizations from the 128-member ensemble for the first monitoring step.
These simulations started from hydrostatic pressure with no prior
CO\(_2\) injection, and the injection rate remained zero. We checked
whether reservoir-cell pressures exceeded \(\mathbf{p}_{\max}[i,j]\)
without CO\(_2\) injection. We use this increment to set the
reservoir-cell pressure limit in the synthetic simulations.

\subsection{BHP on the Ground-Truth Permeability
Realization}\label{sec-appendix-bhp}

\begin{figure}[!htbp]

\centering{

\includegraphics[width=1\linewidth,height=\textheight,keepaspectratio]{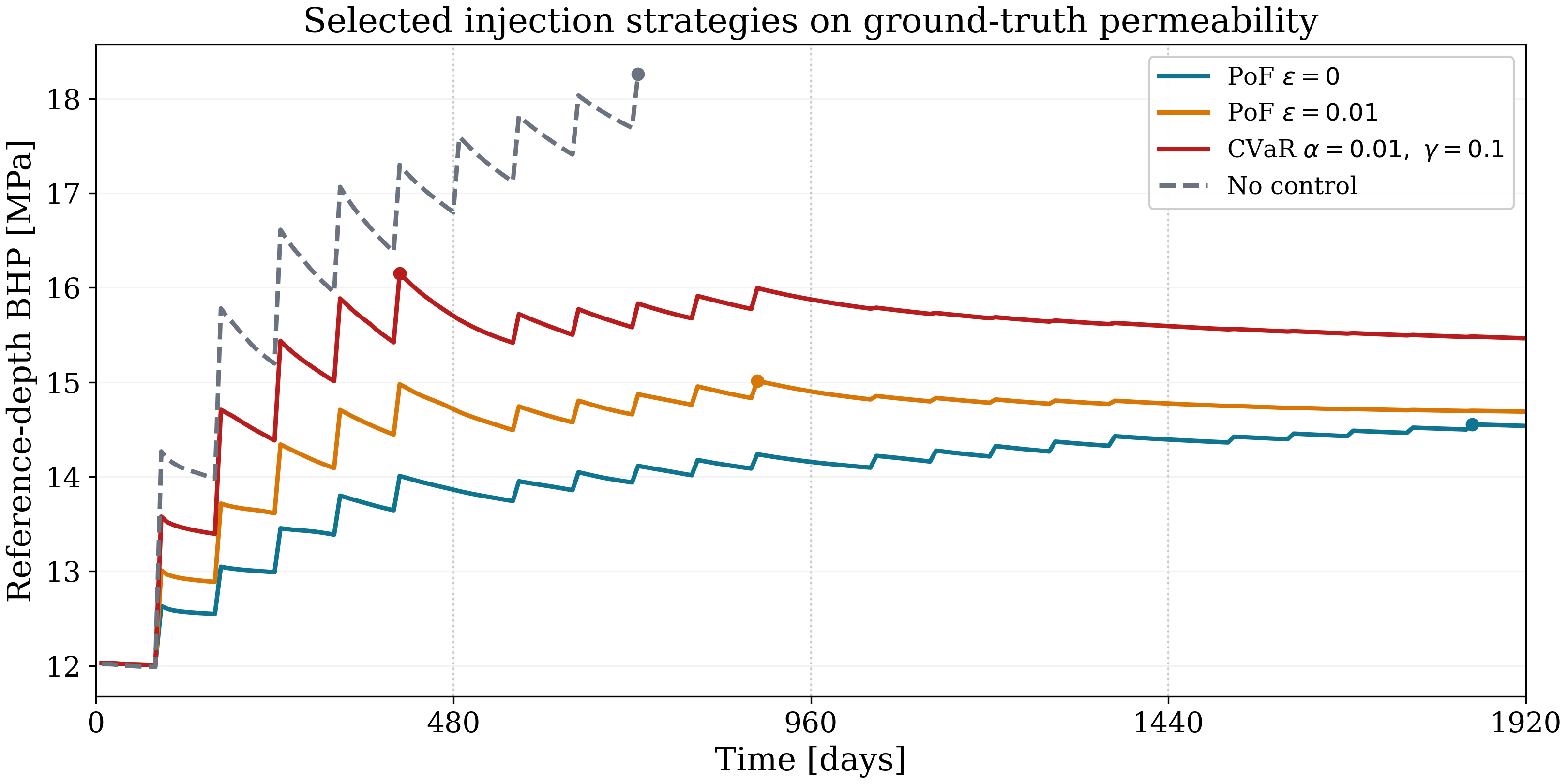}

}

\caption{\label{fig-bhp-ground-truth}Ground-truth BHP for the four
selected strategies. Maximum saved BHPs over 1920 days are 14.554 MPa
for PoF \(\varepsilon=0\), 15.013 MPa for PoF \(\varepsilon=0.01\), and
16.149 MPa for CVaR \(\alpha=0.01\), \(\gamma=0.1\). No control reaches
18.262 MPa at its day-728 shutdown. Filled circles mark maxima; vertical
dotted lines mark monitoring-step boundaries}

\end{figure}

Figure~\ref{fig-bhp-ground-truth} shows absolute BHP at the injector
reference depth of 1196.875 m, using simulation outputs saved every
eight days. BHP and reservoir-cell pressure are related through the well
equations {[}\citeproc{ref-kourounis2014adjoint}{41}{]}. The
reservoir-cell pressure limit \(\mathbf{p}_{\max}[i,j]\) is not used as
a BHP operating limit. Establishing a well-specific BHP limit requires
formation-pressure and well-integrity information
{[}\citeproc{ref-EPA2013WellMonitoring}{43}{]}. The available model data
do not establish such a limit, so these histories are post-hoc
diagnostics rather than a limit-compliance assessment.

\section{Extended Posterior-State and Rate-Selection
Results}\label{sec-appendix-extended}

This appendix extends the posterior statistics in
Figure~\ref{fig-posterior_pointwise_mean} and
Figure~\ref{fig-posterior_pointwise_std} to monitoring steps \(k=2,3,4\)
(days 960, 1440, and 1920), and presents the corresponding endpoint
distributions used for rate selection. All figures use the same column
order: PoF \(\varepsilon=0.0\), PoF \(\varepsilon=0.01\), and CVaR
\(\alpha=0.01\), \(\gamma=0.1\).

The maps summarize \(M=128\) posterior samples per case. Their rows show
relative safety margin, pressure difference from the initial hydrostatic
pressure, and CO\(_2\) saturation, with common color scales for each
quantity. The mean-margin annotations count cells where posterior mean
pressure exceeds the local limit at \(t_k\); they do not count
exceedances across samples or over the monitoring interval. The
standard-deviation maps show where the posterior samples differ.

The histograms show counts of optimized endpoints \(q_k^{(m)}\), each
the sixth rate in a 12-rate MPC schedule; the ECDFs show their
cumulative fraction. These ECDF figures use \(B=5000\) bootstrap
resamples for pointwise 95\% confidence intervals. Insets distinguish
the upper-bound crossing used to select \(q_k^\star\) from the ECDF and
lower-bound crossings at \(p=0.01\). The histogram's interpolated 1\%
quantile is distinct from the selected endpoint.

The posterior maps use all 128 samples, whereas the rate distributions
include only pairs with feasible optimized endpoints. For PoF
\(\varepsilon=0.0\), these counts are 128, 127, 124, and 122 at steps
1--4; the other two cases retain 128 at every step. PoF
\(\varepsilon=0.0\) permits no positive cell-time loss. For the excluded
pairs, the constraint remained violated at the minimum tested
horizon-end rate of \(10^{-4}\) m\(^3\)/s. Lowering this endpoint leaves
the posterior initial state and starting rate unchanged. These solver
outcomes concern the tested schedules, not every possible injection
schedule.

\subsection{Step 2}\label{step-2}

\begin{figure}

\centering{

\includegraphics[width=0.98\linewidth,height=\textheight,keepaspectratio]{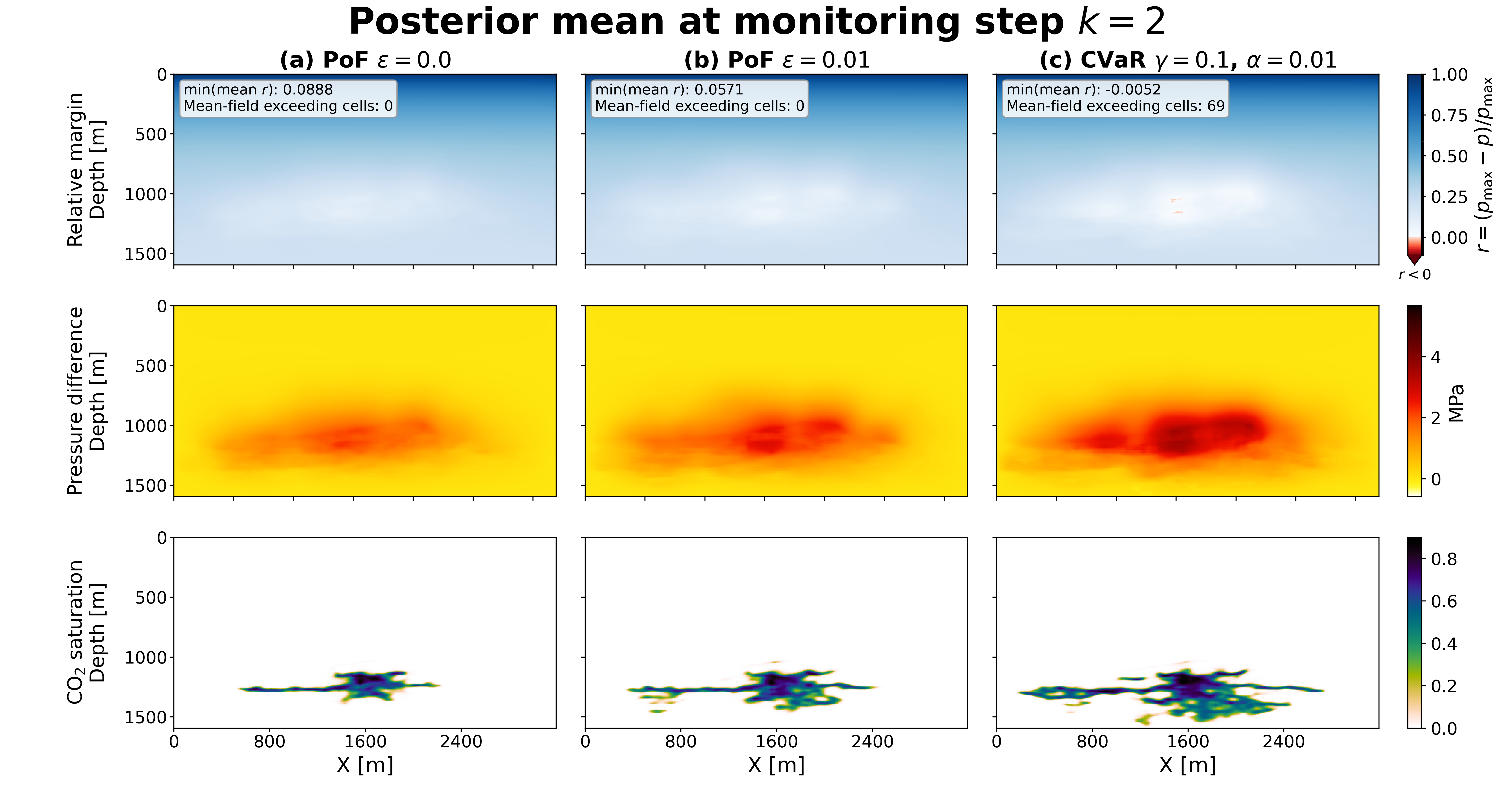}

}

\caption{\label{fig-posterior_mean_step2}Posterior means at \(k=2\) (day
960): relative safety margin, pressure difference (MPa), and CO\(_2\)
saturation. Columns and annotations follow
Figure~\ref{fig-posterior_pointwise_mean}; red marks negative mean
margins}

\end{figure}

\begin{figure}

\centering{

\includegraphics[width=0.98\linewidth,height=\textheight,keepaspectratio]{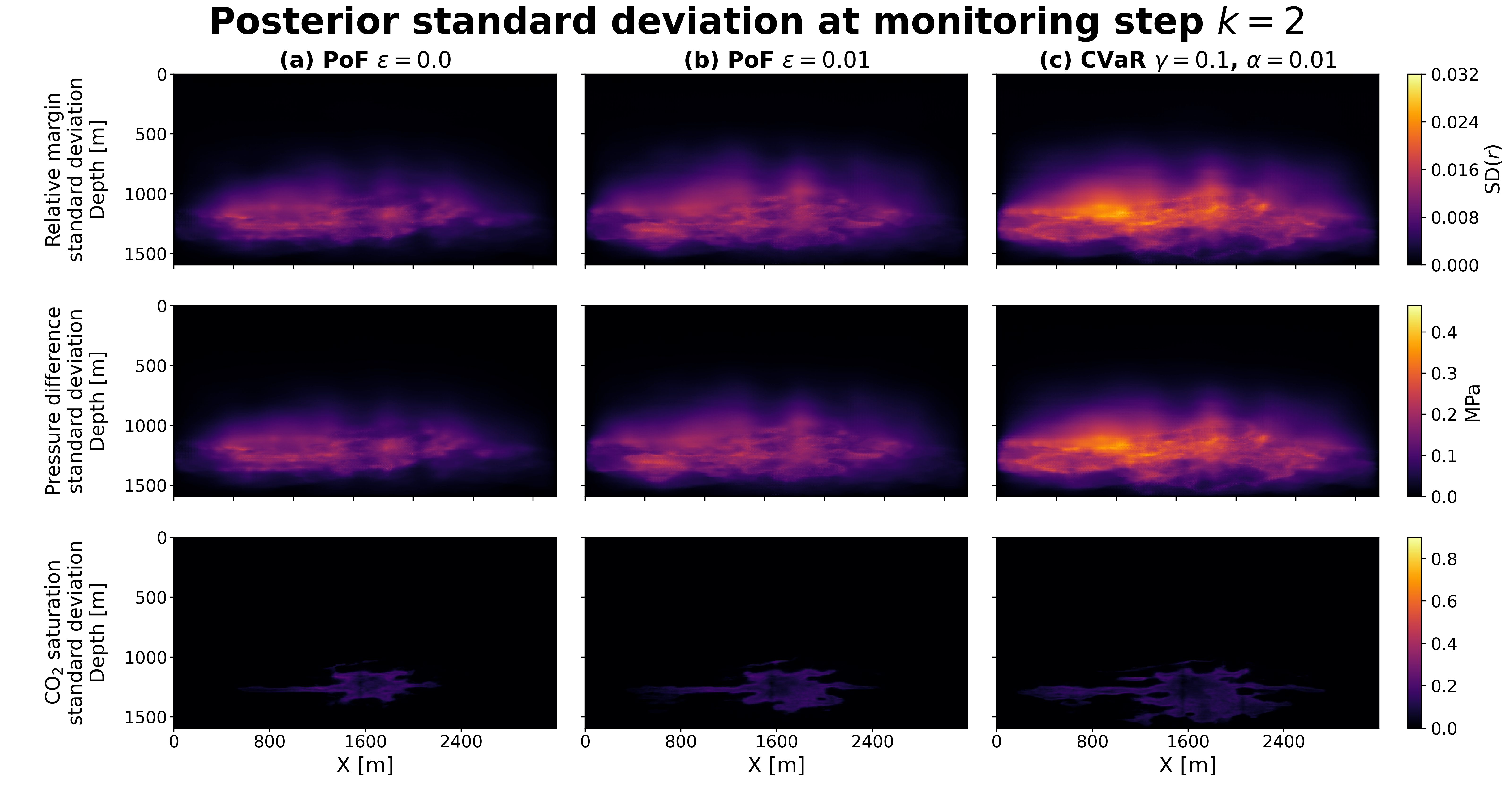}

}

\caption{\label{fig-posterior_std_step2}Posterior standard deviations at
\(k=2\) (day 960). Rows show relative safety margin, pressure difference
(MPa), and CO\(_2\) saturation; columns follow
Figure~\ref{fig-posterior_mean_step2}}

\end{figure}

\begin{figure}

\centering{

\includegraphics[width=1\linewidth,height=\textheight,keepaspectratio]{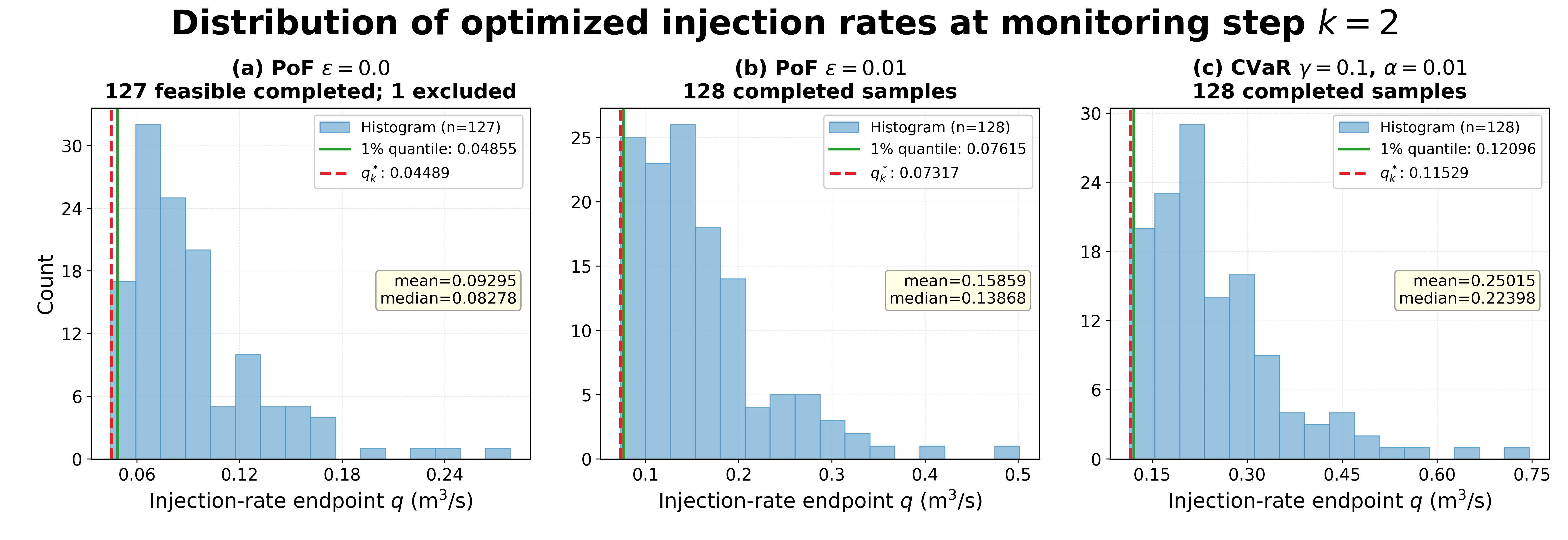}

}

\caption{\label{fig-extended_step2}Optimized endpoint histograms at
monitoring step \(k=2\). Axes show injection-rate endpoints in m\(^3\)/s
and bin counts. Green lines mark 1\% sample quantiles; red dashed lines
mark selected endpoints \(q_k^\star\). Columns follow
Figure~\ref{fig-posterior_pointwise_mean}. PoF \(\varepsilon=0.0\) has
127 feasible endpoints after one exclusion; the other cases have 128
each}

\end{figure}

\begin{figure}

\centering{

\includegraphics[width=1\linewidth,height=\textheight,keepaspectratio]{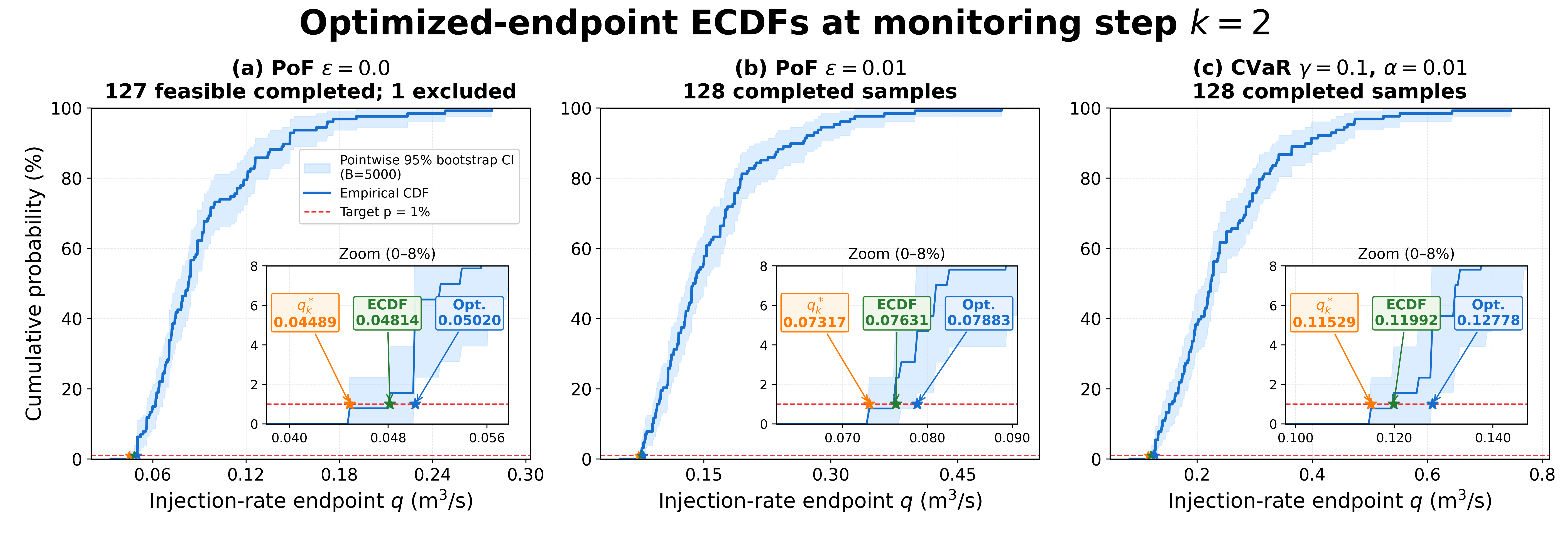}

}

\caption{\label{fig-extended_ecdf_step2}ECDFs for the endpoints in
Figure~\ref{fig-extended_step2}, with cumulative fractions in percent.
Shading shows pointwise 95\% bootstrap confidence intervals
(\(B=5000\)). Insets magnify the 0--8\% range. Orange, green, and blue
stars mark the upper-bound, ECDF, and lower-bound crossings at
\(p=1\%\); orange marks the selected endpoint \(q_k^\star\)}

\end{figure}

At step 2, the selected CVaR case has lower mean safety margins, greater
pressure buildup, and a larger CO\(_2\) plume than PoF
\(\varepsilon=0.0\) (Figure~\ref{fig-posterior_mean_step2}). A localized
region of negative mean margin appears in the CVaR panel.
Figure~\ref{fig-posterior_std_step2} shows pressure uncertainty over a
broader region than the saturation uncertainty concentrated around the
plume. The histograms in Figure~\ref{fig-extended_step2} and ECDFs in
Figure~\ref{fig-extended_ecdf_step2} give selected endpoints of 0.04489,
0.07317, and 0.11529 m\(^3\)/s for PoF \(\varepsilon=0.0\), PoF
\(\varepsilon=0.01\), and CVaR, respectively.

\subsection{Step 3}\label{step-3}

\begin{figure}

\centering{

\includegraphics[width=0.98\linewidth,height=\textheight,keepaspectratio]{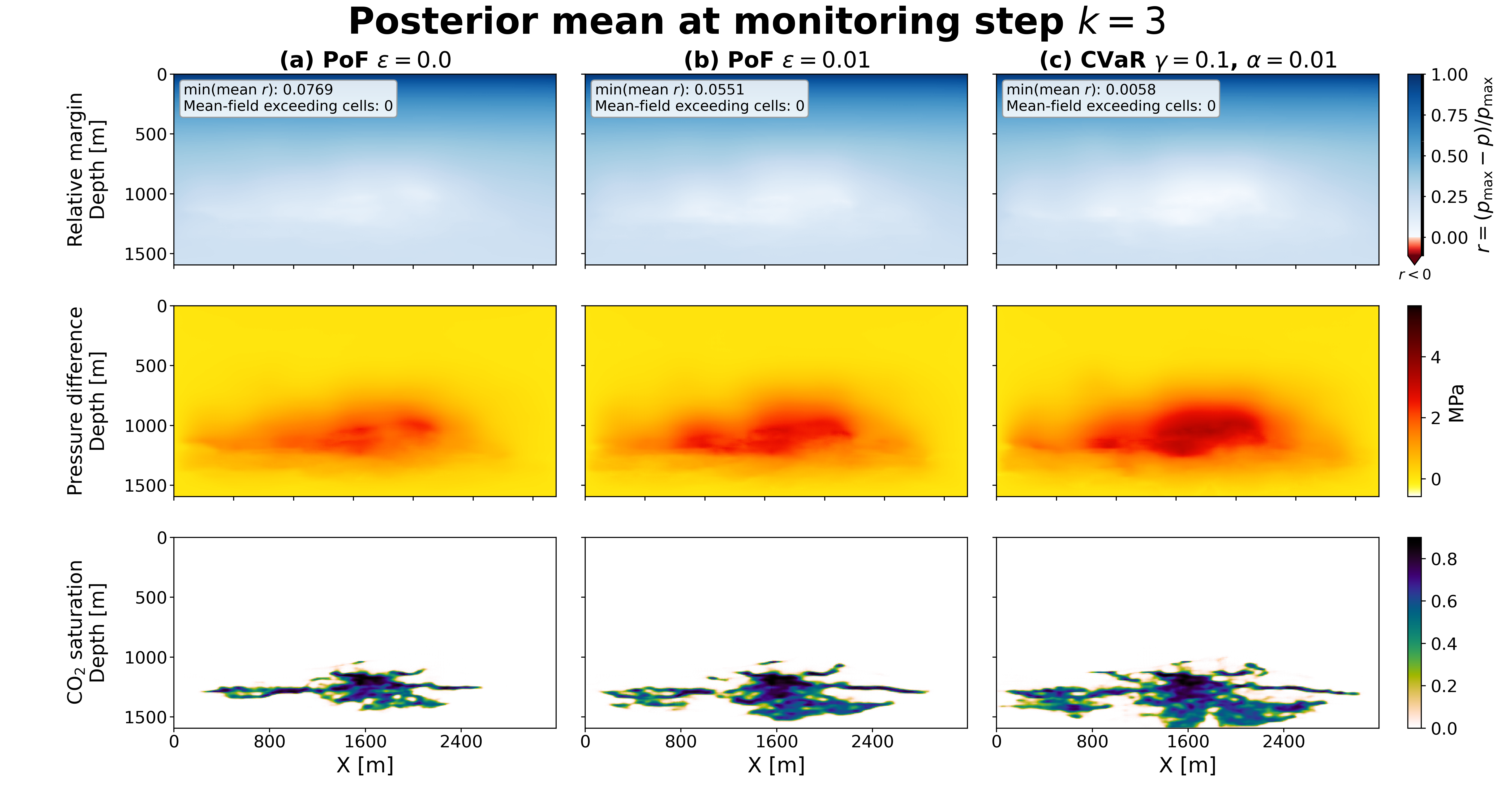}

}

\caption{\label{fig-posterior_mean_step3}Posterior means at \(k=3\) (day
1440): relative safety margin, pressure difference (MPa), and CO\(_2\)
saturation. Columns and annotations follow
Figure~\ref{fig-posterior_pointwise_mean}}

\end{figure}

\begin{figure}

\centering{

\includegraphics[width=0.98\linewidth,height=\textheight,keepaspectratio]{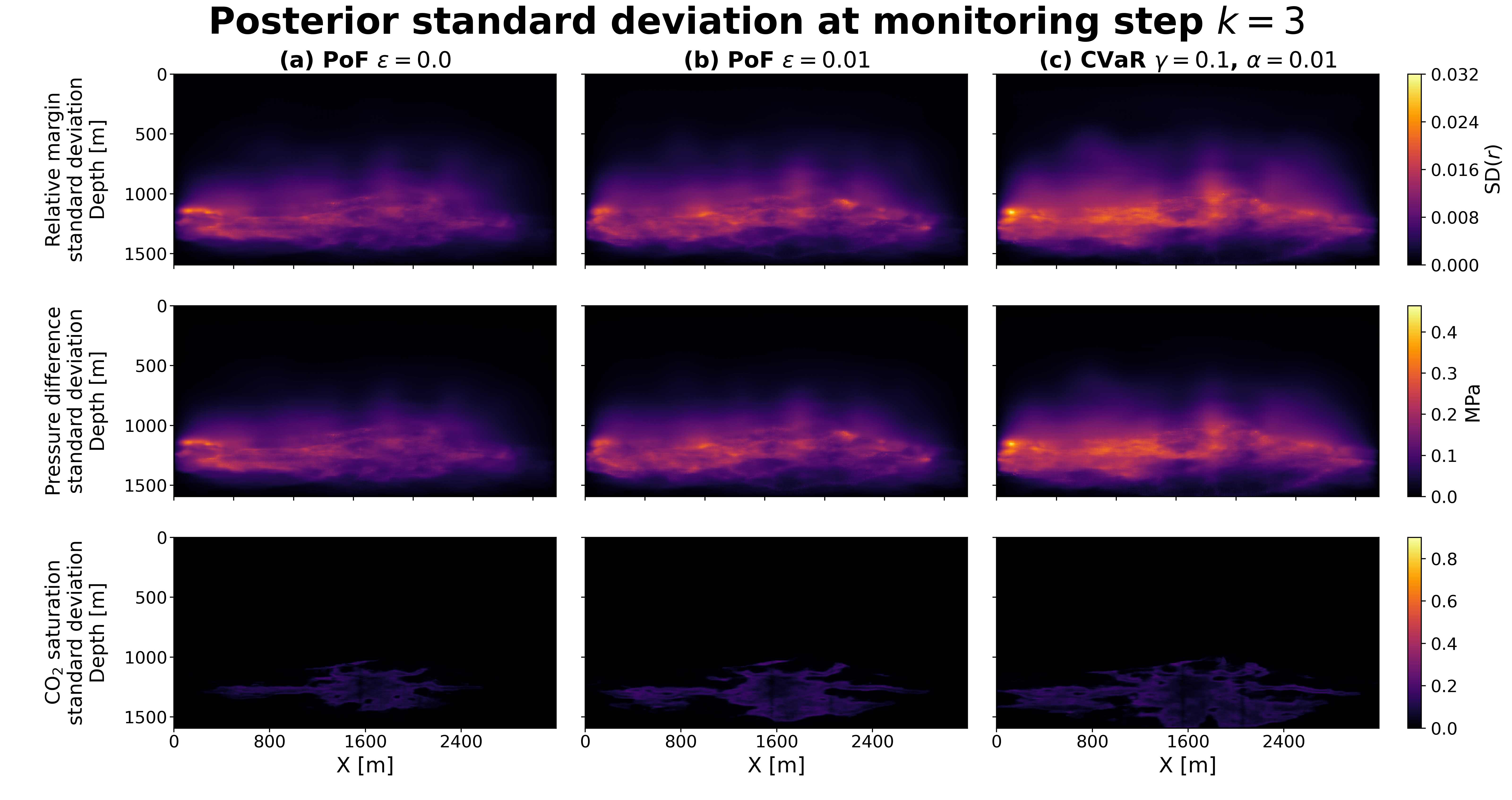}

}

\caption{\label{fig-posterior_std_step3}Posterior standard deviations at
\(k=3\) (day 1440). Rows show relative safety margin, pressure
difference (MPa), and CO\(_2\) saturation; columns follow
Figure~\ref{fig-posterior_mean_step3}}

\end{figure}

\begin{figure}

\centering{

\includegraphics[width=1\linewidth,height=\textheight,keepaspectratio]{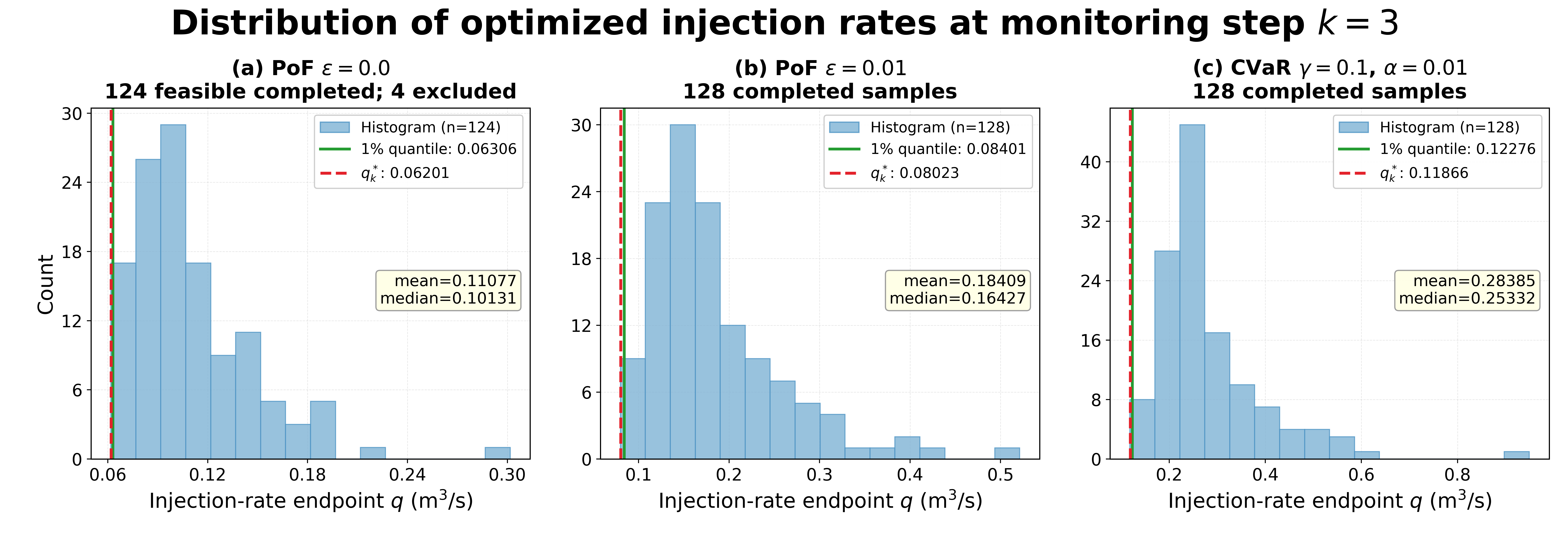}

}

\caption{\label{fig-extended_step3}Optimized endpoint histograms at
\(k=3\), with axes and markers as in Figure~\ref{fig-extended_step2}.
PoF \(\varepsilon=0.0\) has 124 feasible endpoints after four
exclusions; the other cases have 128 each}

\end{figure}

\begin{figure}

\centering{

\includegraphics[width=1\linewidth,height=\textheight,keepaspectratio]{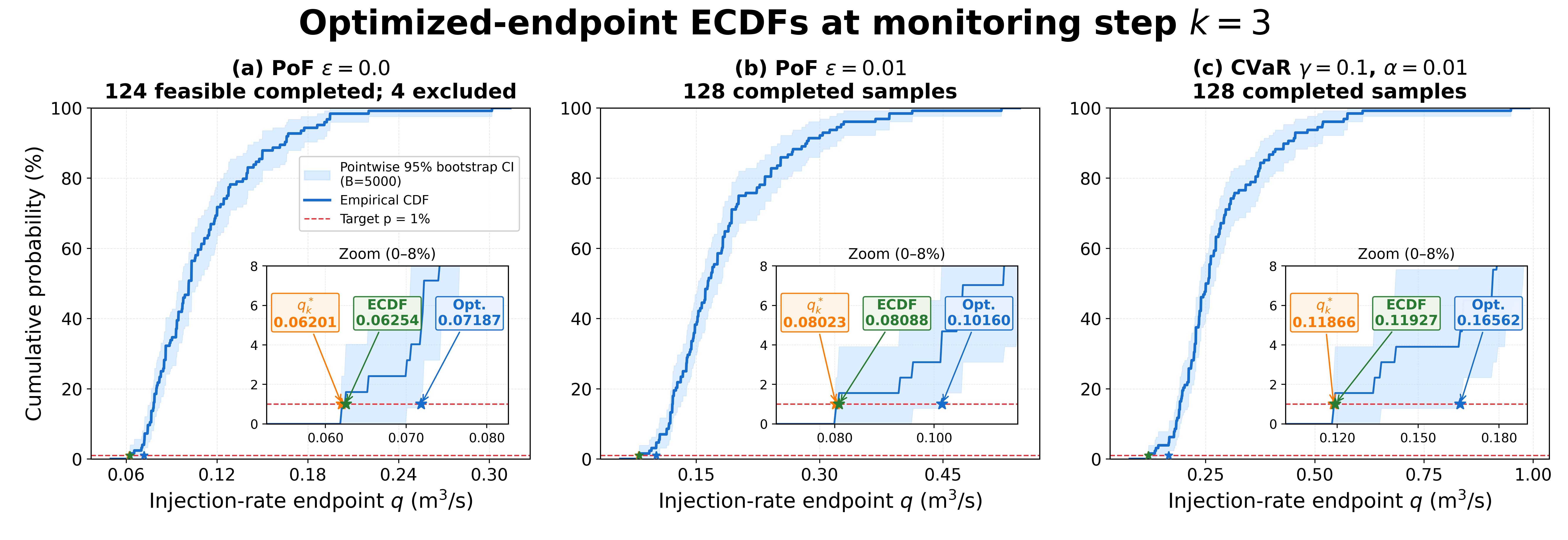}

}

\caption{\label{fig-extended_ecdf_step3}ECDFs of optimized
injection-rate endpoints at monitoring step \(k=3\), using the samples
in Figure~\ref{fig-extended_step3}. Axes, pointwise 95\% bootstrap
intervals (\(B=5000\)), and crossing markers follow
Figure~\ref{fig-extended_ecdf_step2}. Insets show how the three
crossings differ near \(p=1\%\); orange stars identify the selected
endpoints}

\end{figure}

At step 3, the CO\(_2\) plumes extend farther laterally than at step 2,
and the CVaR case retains the lowest minimum mean safety margin
(Figure~\ref{fig-posterior_mean_step3}).
Figure~\ref{fig-posterior_std_step3} shows the corresponding uncertainty
in margin, pressure difference, and saturation. The histograms in
Figure~\ref{fig-extended_step3} and ECDFs in
Figure~\ref{fig-extended_ecdf_step3} retain the same ordering of
selected endpoints: 0.06201, 0.08023, and 0.11866 m\(^3\)/s for the two
PoF cases and CVaR, respectively.

\subsection{Step 4}\label{step-4}

\begin{figure}

\centering{

\includegraphics[width=0.98\linewidth,height=\textheight,keepaspectratio]{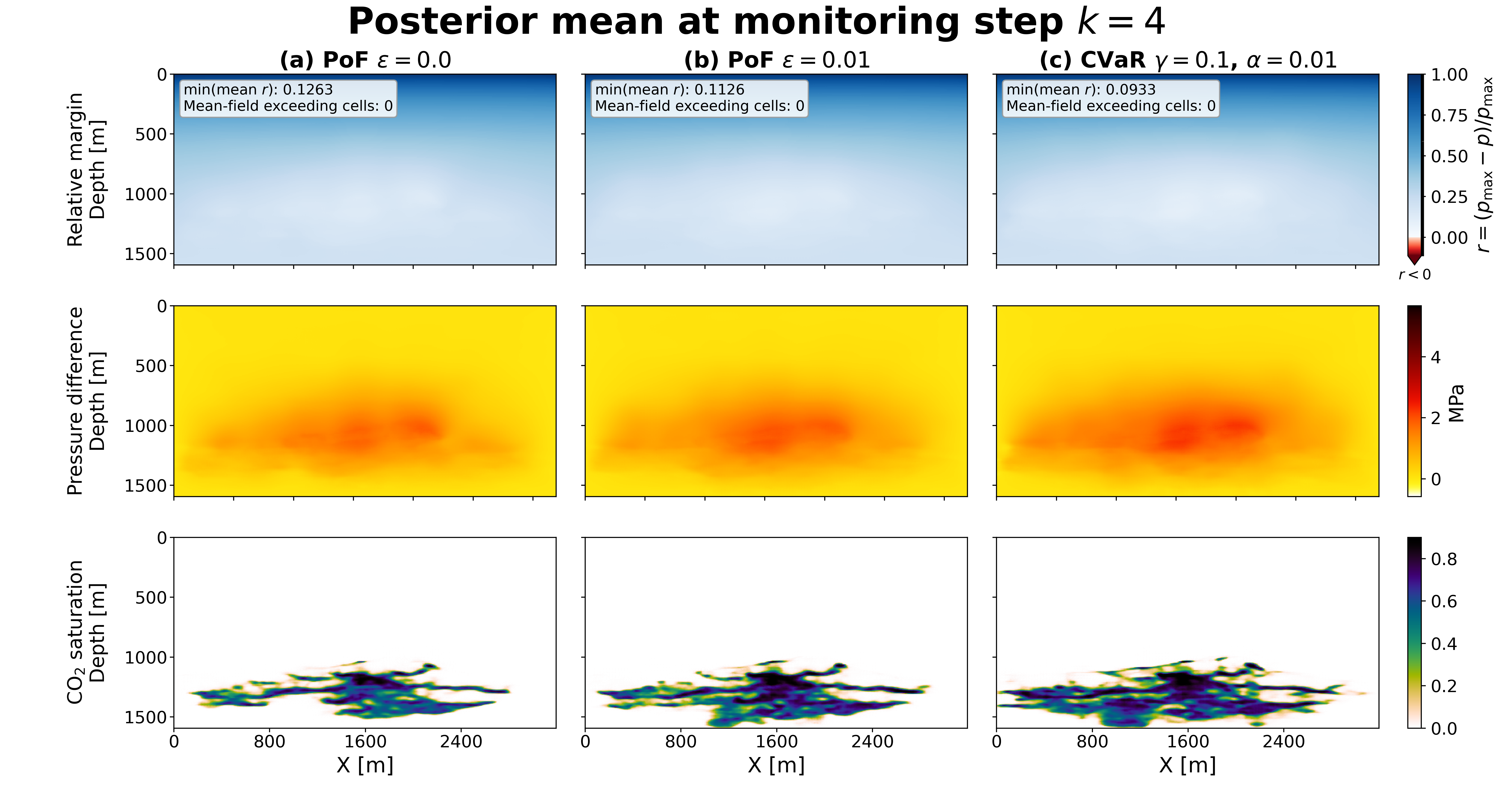}

}

\caption{\label{fig-posterior_mean_step4}Posterior means at \(k=4\) (day
1920): relative safety margin, pressure difference (MPa), and CO\(_2\)
saturation. Columns and annotations follow
Figure~\ref{fig-posterior_pointwise_mean}}

\end{figure}

\begin{figure}

\centering{

\includegraphics[width=0.98\linewidth,height=\textheight,keepaspectratio]{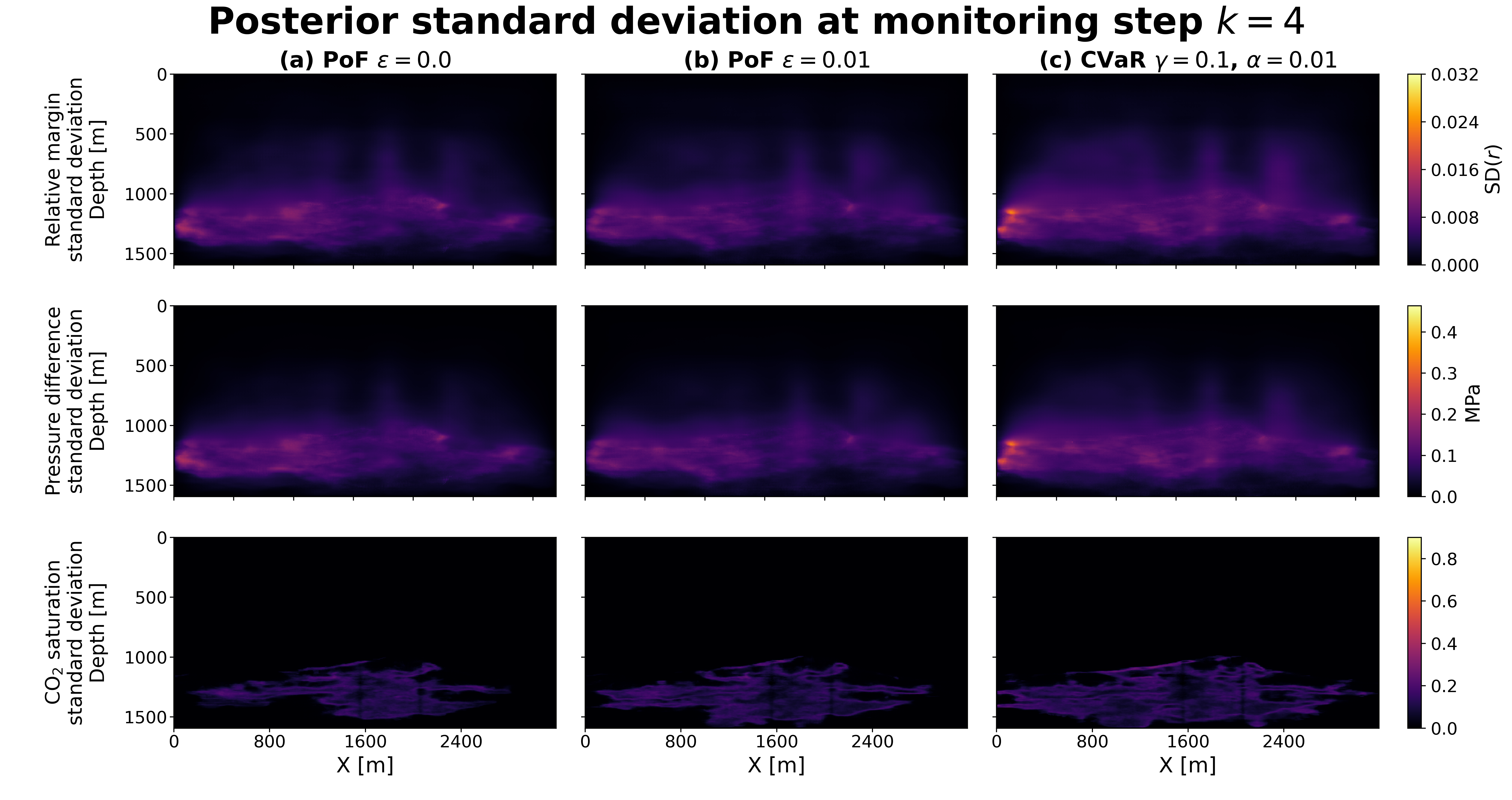}

}

\caption{\label{fig-posterior_std_step4}Posterior standard deviations at
\(k=4\) (day 1920). Rows show relative safety margin, pressure
difference (MPa), and CO\(_2\) saturation; columns follow
Figure~\ref{fig-posterior_mean_step4}}

\end{figure}

\begin{figure}

\centering{

\includegraphics[width=1\linewidth,height=\textheight,keepaspectratio]{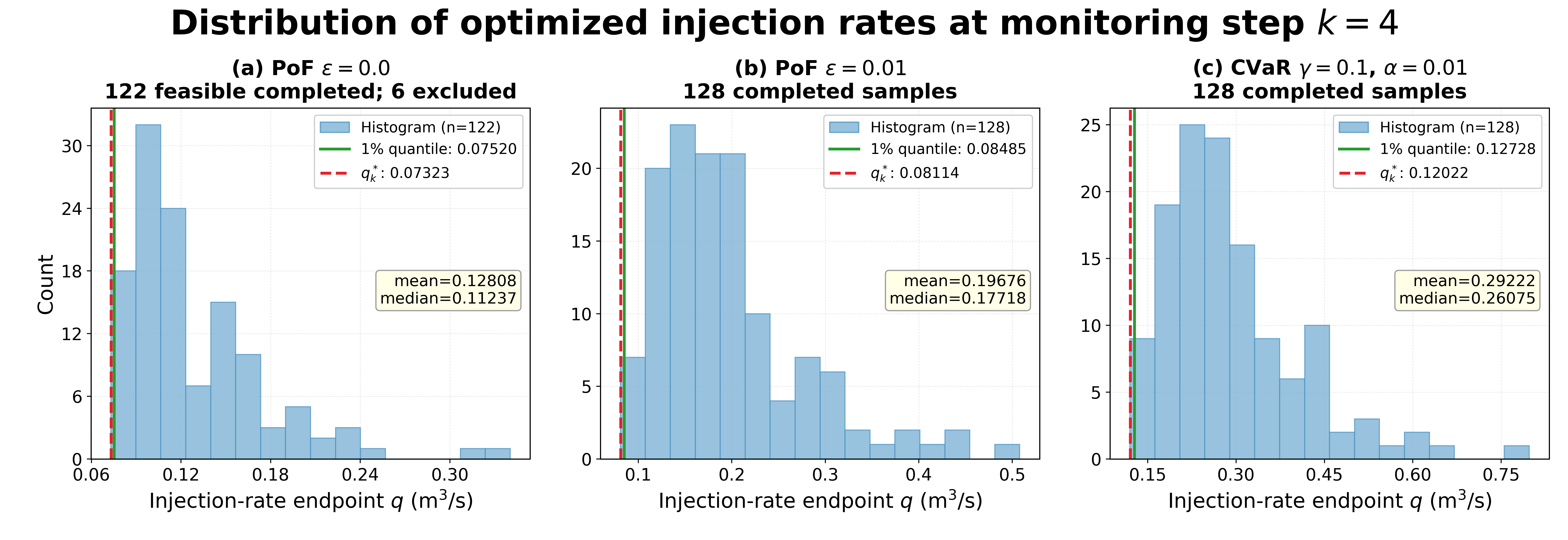}

}

\caption{\label{fig-extended_step4}Optimized endpoint histograms at
\(k=4\), with axes and markers as in Figure~\ref{fig-extended_step2}.
PoF \(\varepsilon=0.0\) has 122 feasible endpoints after six exclusions;
the other cases have 128 each}

\end{figure}

\begin{figure}

\centering{

\includegraphics[width=1\linewidth,height=\textheight,keepaspectratio]{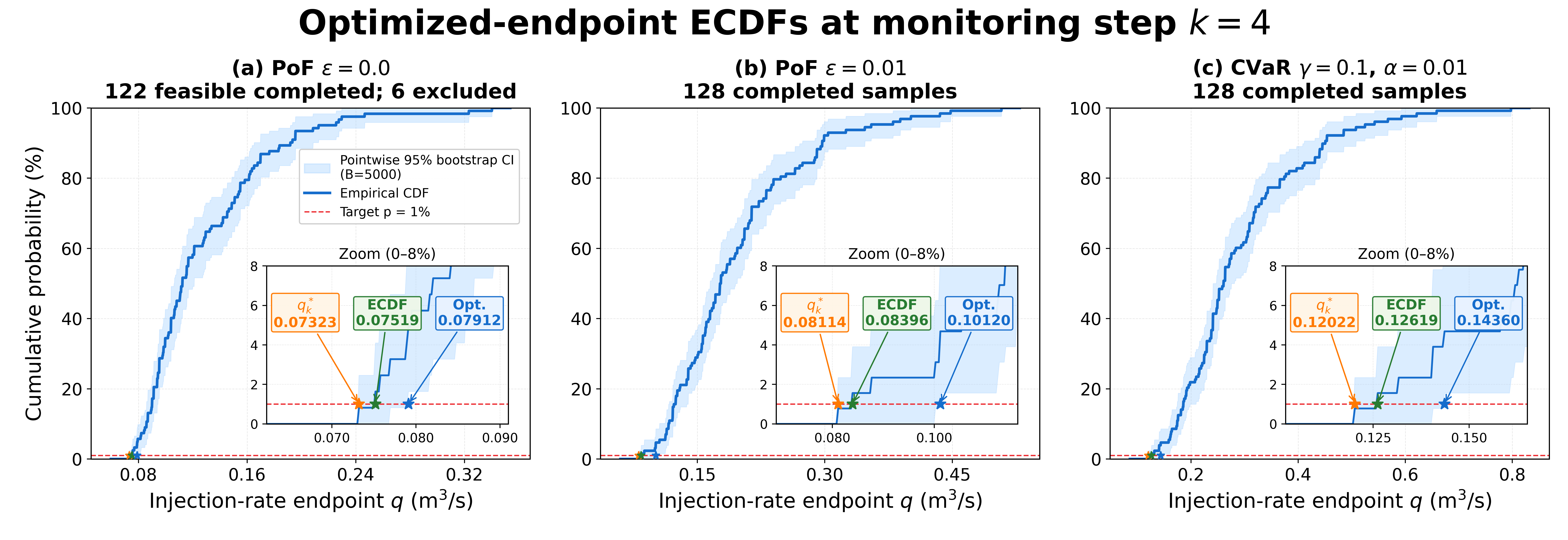}

}

\caption{\label{fig-extended_ecdf_step4}ECDFs of optimized
injection-rate endpoints at monitoring step \(k=4\), using the samples
in Figure~\ref{fig-extended_step4}. Axes, pointwise 95\% bootstrap
intervals (\(B=5000\)), and crossing markers follow
Figure~\ref{fig-extended_ecdf_step2}. Insets show the 0--8\% range;
orange stars identify the selected endpoints at the upper-bound
crossings}

\end{figure}

At step 4, the posterior mean margin is positive throughout the
displayed domain for all three cases, while the CVaR case has the
largest plume (Figure~\ref{fig-posterior_mean_step4}). The standard
deviations in Figure~\ref{fig-posterior_std_step4} describe uncertainty
around these mean values, so a positive mean margin does not imply that
every posterior sample is below the pressure limit.
Figure~\ref{fig-extended_step4} and Figure~\ref{fig-extended_ecdf_step4}
give selected endpoints of 0.07323, 0.08114, and 0.12022 m\(^3\)/s for
the two PoF cases and CVaR, respectively. Across all three later steps,
the selected CVaR endpoint is higher than either PoF endpoint.

\clearpage
\begin{spacing}{1.15}

\section*{Statements and
Declarations}\label{statements-and-declarations}
\addcontentsline{toc}{section}{Statements and Declarations}

\subsection*{Funding}\label{funding}
\addcontentsline{toc}{subsection}{Funding}

This work was supported by the Georgia Research Alliance, the partners
of the ML4Seismic Center, and the U.S. National Science Foundation under
Grant No.~OAC-2203821.

\subsection*{Competing Interests}\label{competing-interests}
\addcontentsline{toc}{subsection}{Competing Interests}

The authors have no relevant financial or non-financial interests to
disclose.

\subsection*{Author Contributions}\label{author-contributions}
\addcontentsline{toc}{subsection}{Author Contributions}

Haoyun Li developed the control methodology and computational workflow,
conducted the numerical experiments, analyzed the results, prepared the
figures, and drafted the manuscript. Abhinav Prakash Gahlot developed
the digital-shadow monitoring component and contributed to methodology,
software, and manuscript revision. Ziyi Yin contributed to
conceptualization, methodology, interpretation, and manuscript revision.
Felix J. Herrmann contributed to conceptualization, supervision, funding
acquisition, and manuscript revision.

\subsection*{Data and Code
Availability}\label{data-and-code-availability}
\addcontentsline{toc}{subsection}{Data and Code Availability}

The study uses synthetic reservoir models and simulated monitoring data.
The optimization software and study-specific scripts are publicly
available at \url{https://github.com/slimgroup/optim_injr_DT}. The
reservoir simulations use the open-source JutulDarcy.jl software
available at \url{https://github.com/sintefmath/JutulDarcy.jl}. The
minimal supporting data needed to interpret the reported figures and
rate-selection results will be deposited before publication. During peer
review, supporting outputs are available from the corresponding author
on reasonable request.

\subsection*{Use of Generative AI}\label{use-of-generative-ai}
\addcontentsline{toc}{subsection}{Use of Generative AI}

Generative AI tools (ChatGPT and Codex) assisted with manuscript
organization, drafting and revision of text, explanations of notation,
literature searches, and consistency checks. They also assisted with
code for conceptual diagrams. AI output is not a source of scientific
evidence. The authors retain responsibility for verifying scientific
claims, equations, numerical results, and references against the cited
sources and computational records, and for approving the final
manuscript.

\end{spacing}

\phantomsection\label{refs}

\end{document}